\documentclass[preprint]{ptephy_om}

\preprintnumber{KYUSHU-HET-396} 

\usepackage{graphics}

\usepackage{amsmath} 
\usepackage{amsthm} 
\usepackage{amssymb}
\usepackage{url} 
\usepackage{stmaryrd}
\usepackage{tikz}
\usepackage{tikz-feynhand}
\usepackage{mathtools}
\usepackage{bm}
\usepackage{booktabs}
\usepackage{subcaption}
\usepackage{color}
\usepackage[most]{tcolorbox}
\usepackage{soul}

\newif\ifmarkchanges
\markchangestrue
\ifmarkchanges
  \newtcolorbox{changed}{breakable,enhanced,colback=yellow!45,
    colframe=yellow!45,boxrule=0pt,arc=0pt,left=0pt,right=0pt,top=1pt,
    bottom=1pt,boxsep=0pt,before upper={\parindent=1em}}
  \sethlcolor{yellow}
  \soulregister{\cite}{7}
  \soulregister{\ref}{7}
  \soulregister{\eqref}{7}

\else

\fi

\newtheorem{theorem}{Theorem}
\newtheorem{condition}{Condition}

\newtheorem{corollary}{Corollary}

\DeclareMathOperator{\tr}{tr}

\numberwithin{equation}{section}

\allowdisplaybreaks

\begin{document}

\title{Unitarity constraints on the asymptotic safety of Abelian gauge theories in four dimensions}


\author[1]{Sorato Nagao}
\affil[1]{Department of Physics, Kyushu University, 744 Motooka, Nishi-ku,
Fukuoka 819-0395, Japan}

\author[1,2]{Hiroshi Suzuki}
\affil[2]{Quantum and Spacetime Research Institute (QuaSR), Kyushu University,
744 Motooka, Nishi-ku, Fukuoka 819-0395, Japan}





\begin{abstract}%
Interacting fixed points of the Wilsonian renormalization group (RG) in gauge
theories may provide new ways to define quantum field theories of elementary
particles. We show that, in four-dimensional (4D) $U(1)$ gauge theory, the
$\beta$~function of the gauge coupling, suitably normalized, is nonnegative on
any unitary renormalized trajectory of the Wilsonian exact RG (ERG),
irrespective of the field content and other interactions, as long as gravity is
absent. No truncation of the Wilson action is assumed. This is the ERG
counterpart of the classic observation, going back to K\"all\'en and to
Gell-Mann and Low, that the effective charge increases monotonically toward
short distances. For this, we use the gradient flow ERG, in which the gauge
coupling is defined through the gauge symmetry of the Wilson action, its
$\beta$~function is given by the anomalous dimension~$\gamma_A$ of the gauge
field as~$\beta=\gamma_Ae$, and the squared gauge coupling becomes exactly the
effective charge of the bare theory. Spectral positivity then gives, in
$D\geq3$~dimensions, $\gamma_A\geq-\epsilon$, where~$\epsilon:=(4-D)/2$, with
equality only for a free gauge field. In 4D, at any unitary fixed point with a
vanishing gauge coupling, the gauge coupling is thus irrelevant or marginally
irrelevant, unless the gauge field has no source. At a unitary fixed point with
a nonzero gauge coupling, assuming in addition conformal invariance and
factorization of the free Maxwell sector, no relevant or marginally relevant
local deformation makes the gauge coupling run. These results severely
constrain asymptotic safety in Abelian gauge theories without gravity. As an
illustration, we show that a fixed point of QED with the Pauli term in the
large-$N_f$ approximation, at which~$\gamma_A^*=-1$, violates spectral
positivity.
\end{abstract}

\subjectindex{B00,B05,B31,B32}

\maketitle

\section{Introduction}
\label{sec:1}
Interacting fixed points of the Wilsonian renormalization group (RG) in gauge
theories are of great interest, since they may provide new ways to define
quantum field theories of elementary particles. If, at such a fixed point, the
gauge coupling is relevant or marginally relevant, the gauge interaction is
nonperturbatively renormalizable, i.e., asymptotically
safe~\cite{Weinberg:1980gg,Niedermaier:2006wt,Reuter:2019byg}, and the theory
provides its UV completion. For Abelian gauge theories, perturbation theory
offers no such possibility. In quantum electrodynamics (QED), the
$\beta$~function of the gauge coupling is positive in perturbation theory: the
gauge coupling grows toward the ultraviolet (UV) and hits the Landau
pole~\cite{Landau:1955iou}. Lattice simulations of noncompact QED also suggest
that the theory is trivial, i.e., that the renormalized coupling vanishes in
the continuum limit~\cite{Gockeler:1997dn,Kim:2000rr,Kim:2001am}. In
perturbation theory, no renormalizable field theory without non-Abelian gauge
fields can be asymptotically free~\cite{Coleman:1973sx}.

Whether an Abelian gauge theory can nevertheless be asymptotically safe when
other interactions coexist with the minimal gauge interaction has been studied
for many years. The strongly coupled phase associated with dynamical chiral
symmetry breaking was proposed as a nontrivial continuum limit of
QED~\cite{Miransky:1984ef,Bardeen:1985sm,Leung:1985sn}; this leads to the
gauged Nambu--Jona-Lasinio (NJL) model, i.e., QED with four-fermion
interactions (see Refs.~\cite{Kim:2001am,Nagao:2026uxd} and references
therein). More recently, it was proposed that QED supplemented by the Pauli
term~$\Bar{\psi}\sigma_{\mu\nu}F_{\mu\nu}\psi$, which is perturbatively
nonrenormalizable, possesses non-Gaussian fixed points at which the gauge
coupling is asymptotically free~\cite{Gies:2020xuh,Gies:2022aiz,Gies:2024ugz};
see also Ref.~\cite{Djukanovic:2017thn} for a discussion from the viewpoint of
effective field theory and Ref.~\cite{Nagao:2026ozv} for our analysis. Such
fixed points are typically found within truncations of the Wilson action, and
it is important to know what constraints hold beyond any truncation.

A natural source of such constraints is unitarity. It is widely accepted that
the sign of the $\beta$~function away from the origin is tied to the unitarity,
or positivity, of the physical state space. As observed by
K\"all\'en~\cite{Kallen:1952zz} and by Gell-Mann and
Low~\cite{Gell-Mann:1954yli}, the spectral representation of the photon
propagator with a positive spectral function implies that the electric charge
is screened, i.e., that the effective charge defined through the photon
propagator increases monotonically toward short distances. This classic
observation, however, concerns the effective charge of the bare theory, whereas
fixed points of the Wilsonian RG are found for the gauge coupling of the Wilson
action, and the two are in general not directly related. The question is thus
whether the observation can be formulated for the Wilsonian RG flow itself.

In this paper, we answer this question affirmatively. We show that, in
four-dimensional (4D) $U(1)$ gauge theory, the $\beta$~function of the gauge
coupling, suitably normalized, is nonnegative on any unitary
(reflection-positive) renormalized trajectory of the Wilsonian exact RG
(ERG)~\cite{Wilson:1973jj,Polchinski:1983gv} (for reviews, see
Refs.~\cite{Pawlowski:2005xe,Igarashi:2009tj,Rosten:2010vm,Dupuis:2020fhh}),
beyond perturbation theory, as long as gravity is absent. No truncation or
particular form of the Wilson action is assumed, and the statement holds
irrespective of the field content and the other, nongravitational,
interactions: the system may contain arbitrary matter fields with, e.g.,
non-Abelian gauge and Yukawa interactions, as in the standard model, whose
$U(1)$ factor is the hypercharge. This is the ERG counterpart of the classic
observation of K\"all\'en and of Gell-Mann and Low recalled above.

To show this, we use the gradient flow ERG
(GFERG)~\cite{Sonoda:2019ibh,Sonoda:2020vut,Sonoda:2022fmk,Sonoda:2025tyu} (see
also Refs.~\cite{Miyakawa:2021hcx,Miyakawa:2021wus,Abe:2022smm,Miyakawa:2022qbz,Miyakawa:2023yob,Haruna:2023spq,Nagao:2025sri,Nagao:2026vaf,Nagao:2026gbq,Nagao:2026uxd,Nagao:2026ozv}),
in which the coarse graining is defined by the gradient
flow~\cite{Narayanan:2006rf,Luscher:2010iy,Luscher:2011bx,Luscher:2013cpa}.
Owing to the gauge covariance of the coarse graining, the
Becchi--Rouet--Stora--Tyutin (BRST) or gauge symmetry is realized in a
particularly simple way in the GFERG, so that the gauge coupling~$e_\tau$ can be
defined, without assuming any particular form of the Wilson action, through the
gauge symmetry of the Wilson action, i.e., the gauge transformation under which
the Wilson action is invariant. Its $\beta$~function,
$\beta(e_\tau):=\Lambda de_\tau/d\Lambda$, where $\Lambda=\mu\mathrm{e}^{-\tau}$
is the cutoff of the Wilson action, is then given by the anomalous
dimension~$\gamma_A$ of the gauge field as~$\beta=\gamma_Ae_\tau$. Moreover, the
two-point function of the gauge field computed with the Wilson action is
exactly related to that of the flowed gauge field of the gradient flow
formalism~\cite{Luscher:2010iy,Luscher:2011bx,Luscher:2013cpa} in the bare
theory. Combining these, we find that, with a suitable normalization of the
gauge field, the squared gauge coupling~$e_\tau^2$ is exactly the effective
charge of the bare theory, $\Lambda^{-2\epsilon}\Lambda^2D_T(\Lambda^2)$, where
$\epsilon:=(4-D)/2$, defined by the transverse gauge field propagator~$D_T$ of
the bare theory. Consequently, $\beta/e_\tau+\epsilon=\gamma_A+\epsilon$ is
exactly given by the logarithmic slope of the effective
charge~$sD_T(s)$ at~$s=\Lambda^2$.

If the theory is unitary, $D_T$ has a spectral representation with a positive
spectral function, which, as recalled above, implies that the effective charge
is a nondecreasing function of the momentum scale. This gives, in
$D\geq3$~dimensions, $\gamma_A\geq-\epsilon$ at every scale on any unitary
renormalized trajectory, with equality only when the $U(1)$ gauge field is
free; in 4D, this is the nonnegativity of the $\beta$~function stated above. At
a fixed point, the unitarity of the fixed-point theory suffices to
show~$\gamma_A^*\geq-\epsilon$. In 4D, this implies that, at any unitary fixed
point with a vanishing gauge coupling, the gauge coupling is irrelevant or
marginally irrelevant, whatever other interactions are present, unless the
gauge field has no source. At a unitary fixed point with a nonzero gauge
coupling, the gauge field is free; assuming in addition conformal invariance
and factorization of the free Maxwell sector, we show that no relevant or
marginally relevant local deformation makes the gauge coupling run. These
results severely constrain asymptotic safety in Abelian gauge theories without
gravity. The argument relies crucially on the fact that the field
strength~$F_{\mu\nu}$ is a physical, gauge-invariant operator, whose two-point
function is subject to spectral positivity. It therefore does not apply to
$U(1)$ gauge theory with gravitational interactions, where $F_{\mu\nu}$ is not
invariant under diffeomorphisms (see Sect.~\ref{sec:6}).

As an illustration, we consider QED with the Pauli term in the leading
large-$N_f$ approximation, which possesses a fixed point in the space of the
gauge and Pauli couplings, at which the gauge coupling is
relevant~\cite{Nagao:2026ozv}. We show that this fixed point, at
which~$\gamma_A^*=-1$, violates spectral positivity: the corresponding
higher-derivative photon propagator is incompatible with a positive spectral
function.

This paper is organized as follows. In~Sect.~\ref{sec:2}, we recapitulate the
GFERG for $U(1)$ gauge theory, define the gauge coupling and its
$\beta$~function, and derive the exact relation between the two-point functions
of the gauge field. In~Sect.~\ref{sec:3}, we derive the spectral representation
of the transverse gauge field propagator without subtractions, relate the gauge
coupling to the effective charge of the bare theory, and show that the
$\beta$~function is bounded from below; we also discuss fixed points and the
relation to the unitarity bounds of conformal field theory.
In~Sect.~\ref{sec:4}, we discuss the consequences in 4D. We show that the gauge
coupling is irrelevant or marginally irrelevant at any fixed point at which it
vanishes, and then examine fixed points at which it is nonzero.
In~Sect.~\ref{sec:5}, we discuss the large-$N_f$ fixed point of QED with the
Pauli term. Section~\ref{sec:6} is devoted to the conclusion, where we also
discuss the case with gravity and implications for condensed-matter systems.
In~Appendix~\ref{sec:A}, we reproduce the GFERG flow equation for reference,
and, in~Appendix~\ref{sec:B}, we derive the spectral representations of the
two-point functions of the field strength and of a conserved current used in
the text.

\section{GFERG for $U(1)$ gauge theory}
\label{sec:2}
As an example, we consider $U(1)$ gauge theory with a Dirac fermion in
$D$-dimensional Euclidean space. Following Ref.~\cite{Sonoda:2025tyu}, we
define the Wilson action~$S_\Lambda[A,\Bar{c},c,\Bar{\psi},\psi]$ in the GFERG
by\footnote{%
Compared with Ref.~\cite{Sonoda:2025tyu}, we have changed the normalization of
the fields as $A_\mu'(t,x)\to\Lambda^{-\epsilon}Z_A(\Lambda)A_\mu'(t,x)$,
$c'(t,x)\to\Lambda^{-\epsilon}Z_A(\Lambda)c'(t,x)$,
and~$\Bar{c}'(t,x)\to\Lambda^{-\epsilon}Z_A(\Lambda)\Bar{c}'(t,x)$. The GFERG for
QED in perturbation theory is studied in detail
in~Ref.~\cite{Miyakawa:2021wus}.}
\begin{align}
   &\mathrm{e}^{S_\Lambda[A,\Bar{c},c,\Bar{\psi},\psi]}
\notag\\
   &:=\mathcal{N}(\Lambda)
   \int[dA'][dc'][d\Bar{c}'][d\psi'][d\Bar{\psi}']\,
\notag\\
   &\qquad\qquad{}
   \times\exp\left\{
   -\frac{\Lambda^2}{2}\int d^Dx\,
   \left[
   A_\mu(x)-\Lambda^{-\epsilon}Z_A(\Lambda)A_\mu'(t,x)
   \right]^2\right\}
\notag\\
   &\qquad\qquad{}
   \times\exp\left\{
   -\Lambda^2\int d^Dx\,
   \left[
   \Bar{c}(x)-Z_{\Bar{c}}(\Lambda)\Lambda^{-\epsilon}Z_A(\Lambda)\Bar{c}'(x)\right]
   \left[c(x)-\Lambda^{-\epsilon}Z_A(\Lambda)c'(t,x)\right]
   \right\}
\notag\\
   &\qquad\qquad{}
   \times\exp\left\{
   i\Lambda\int d^Dx\,
   \left[\Bar{\psi}(x)-Z_\psi(\Lambda)\Bar{\psi}'(t,x)\right]
   \left[\psi(x)-Z_\psi(\Lambda)\psi'(t,x)\right]
   \right\}
\notag\\
   &\qquad\qquad{}
   \times \mathrm{e}^{S[A',\Bar{c}',c',\Bar{\psi}',\psi']},
\label{eq:(2.1)}
\end{align}
where $\Lambda$ is the UV cutoff of the Wilson action, and $A_\mu$, $\Bar{c}$,
$c$, $\Bar{\psi}$, and~$\psi$ are the $U(1)$ gauge field, the Faddeev--Popov
(FP) antighost and ghost fields, and the fermion fields, respectively. The
normalization constant~$\mathcal{N}(\Lambda)$ is correspondingly defined by
\begin{align}
   \mathcal{N}(\Lambda)
   &:=\biggl\{
   \int[dA][dc][d\Bar{c}][d\psi][d\Bar{\psi}]\,
\notag\\
   &\qquad\qquad{}
   \times
   \exp\left[
   -\frac{\Lambda^2}{2}\int d^Dx\,A_\mu(x)^2\right]
   \exp\left[
   -\Lambda^2\int d^Dx\,\Bar{c}(x)c(x)\right]
\notag\\
   &\qquad\qquad{}
   \times
   \exp\left[
   i\Lambda\int d^Dx\,\Bar{\psi}(x)\psi(x)\right]
   \biggr\}^{-1}.
\label{eq:(2.2)}
\end{align}
Equation~\eqref{eq:(2.1)}, the Reuter formula (see, e.g., Eqs.~(2.4) and~(2.5)
of~Ref.~\cite{Reuter:2019byg}), provides a general expression for the Wilson
action. It gives the Wilson action~$S_\Lambda$ at the scale~$\Lambda$ from the
bare action~$S$ defined at the UV cutoff~$\Lambda_0$. In the functional
integral~\eqref{eq:(2.1)}, $A_\mu'(t,x)$ and the other primed fields with the
argument~$t$ are smeared or diffused fields that depend on the parameter~$t$;
they are functionals of the integration variables~$A_\mu'(x)$, etc. The
relation between the two specifies the coarse-graining (block-spin) procedure
in the Wilsonian ERG. The idea of the GFERG is to relate them by the gradient
flow equations~\cite{Luscher:2010iy,Luscher:2011bx,Luscher:2013cpa},
\begin{align}
   \partial_tA_\mu'(t,x)&=\partial_\nu F_{\nu\mu}'(t,x)
   +\alpha_0\partial_\mu\partial_\nu A_\nu'(t,x),&
   A_\mu'(t=0,x)&=A_\mu'(x),
\notag\\
   \partial_t\psi'(t,x)
   &=\left[D_\mu'D_\mu'+i\alpha_0\partial_\mu A_\mu'(t,x)\right]\psi'(t,x),&
   \psi'(t=0,x)&=\psi'(x),
\notag\\
   \partial_t\Bar{\psi}'(t,x)
   &=\Bar{\psi}'(t,x)
   \left[\overleftarrow{D}_\mu'\overleftarrow{D}_\mu'
   -i\alpha_0\partial_\mu A_\mu'(t,x)\right],&
   \Bar{\psi}'(t=0,x)&=\Bar{\psi}'(x),
\label{eq:(2.3)}
\end{align}
where $\alpha_0>0$ is a constant (a gauge-fixing parameter of the gradient
flow; the physics is independent
of~$\alpha_0$~\cite{Luscher:2010iy,Luscher:2011bx,Luscher:2013cpa}),
\begin{equation}
   F_{\mu\nu}'(t,x):=\partial_\mu A_\nu'(t,x)-\partial_\nu A_\mu'(t,x),
\label{eq:(2.4)}
\end{equation}
and
\begin{equation}
   D_\mu':=\partial_\mu-iA_\mu'(t,x),\qquad
   \overleftarrow{D}_\mu':=\overleftarrow{\partial}_\mu+iA_\mu'(t,x).
\label{eq:(2.5)}
\end{equation}
Note that, in these bare variables, the gauge coupling is absorbed into the
gauge potential~$A_\mu'$. For the FP ghost field, we set
\begin{equation}
   \partial_tc'(t,x)=\alpha_0\partial^2 c'(t,x),\qquad
   c'(t=0,x)=c'(x),
\label{eq:(2.6)}
\end{equation}
whereas the FP antighost field is not diffused. The flow time~$t$ is related to
the cutoffs by
\begin{equation}
   t:=\frac{1}{\Lambda^2}-\frac{1}{\Lambda_0^2}.
\label{eq:(2.7)}
\end{equation}
Finally, $Z_A$, $Z_{\Bar{c}}$, and~$Z_\psi$ are the wave-function renormalization
factors of the respective fields. Taking the derivative of~Eq.~\eqref{eq:(2.1)}
with respect to~$\Lambda$, one obtains the ERG equation for the Wilson
action~$S_\Lambda$ [Eq.~(2.8) of~Ref.~\cite{Nagao:2026vaf}]; it is reproduced
in~Appendix~\ref{sec:A}, although our main argument does not rely on it.

We now assume that the bare action~$S$ is invariant under the BRST
transformation corresponding to the $U(1)$ gauge transformation,
\begin{align}
   \delta A_\mu'(x)&=\eta \partial_\mu c'(x),&
   \delta c'(x)&=0,
\notag\\
   \delta\Bar{c}'(x)
   &=\eta\frac{1}{\xi_0}\partial_\mu A_\mu'(x),&& 
\notag\\
   \delta\psi'(x)&=i\eta c'(x)\psi'(x),&
   \delta\Bar{\psi}'(x)&=-i\Bar{\psi}'(x)\eta c'(x),
\label{eq:(2.8)}
\end{align}
where $\eta$ is a Grassmann parameter and $\xi_0$ is the bare gauge-fixing
parameter, which is introduced at this stage as one of the parameters of the
theory. Owing to the gauge covariance of the gradient flow equations, this
induces the BRST transformation of the diffused fields:
\begin{align}
   \delta A_\mu'(t,x)&=\eta \partial_\mu c'(t,x),&
   \delta c'(t,x)&=0,
\notag\\
   \delta\psi'(t,x)&=i\eta c'(t,x)\psi'(t,x),&
   \delta\Bar{\psi}'(t,x)&=-i\Bar{\psi}'(t,x)\eta c'(t,x).
\label{eq:(2.9)}
\end{align}
Then the Wilson action~$S_\Lambda$ in~Eq.~\eqref{eq:(2.1)} satisfies the
Ward--Takahashi (WT) identity associated with the BRST symmetry, which
corresponds to~Eq.~(5.7) of~Ref.~\cite{Sonoda:2025tyu} (adapted to the present
normalization of the fields). In momentum space, it reads\footnote{%
For $D$-dimensional spacetime,
$\int_p:=\int d^Dp/(2\pi)^D$, and~$\delta(p):=(2\pi)^D\delta^D(p)$.}
\begin{align}
   &\int_k\,\biggl\{\frac{\delta}{\delta A_\mu(k)}ik_\mu\Hat{c}(k)
   +\frac{\delta}{\delta\Bar{c}(k)}
   \frac{Z_{\Bar{c}}(\Lambda)}{\xi_0}
   \mathrm{e}^{\alpha_0tk^2}ik_\mu\Hat{A}_\mu(k)
\notag\\
   &\qquad{}
   +\Lambda^\epsilon Z_A(\Lambda)^{-1}\int_p\,
   \left[
   -\frac{\delta}{\delta\psi(p+k)}(-i)\Hat{c}(k)\Hat{\psi}(p)
   -\frac{\delta}{\delta\Bar{\psi}(-p)}\Hat{\Bar{\psi}}(-p-k)(-i)\Hat{c}(k)
   \right]
   \biggr\}\,\mathrm{e}^{S_\Lambda}=0,
\label{eq:(2.10)}
\end{align}
where
\begin{align}
   \Hat{A}_\mu(k)
   &:=A_\mu(k)+\frac{1}{\Lambda^2}\frac{\delta}{\delta A_\mu(-k)},&
   \Hat{c}(k)
   &:=c(k)+\frac{1}{\Lambda^2}\frac{\delta}{\delta\Bar{c}(-k)},&
\notag\\
   \Hat{\psi}(p)
   &:=\psi(p)+\frac{i}{\Lambda}\frac{\delta}{\delta\Bar{\psi}(-p)},&
   \Hat{\Bar{\psi}}(-p)
   &:=\Bar{\psi}(-p)-\frac{i}{\Lambda}\frac{\delta}{\delta\psi(p)}.
\label{eq:(2.11)}
\end{align}
Moreover, in $U(1)$ gauge theory, the FP ghost sector decouples in the Wilson
action, and the GFERG flow equation~\eqref{eq:(A.1)} for this sector can be
solved exactly as (see Ref.~\cite{Nagao:2026vaf})
\begin{equation}
   S_\Lambda^{\mathrm{FP}}=-\int_k\,
   \Bar{c}(-k)\frac{k^2}{\mathrm{e}^{-\alpha_0k^2/\Lambda^2}+k^2/\Lambda^2}c(k).
\label{eq:(2.12)}
\end{equation}
In obtaining this, we have set
$Z_{\Bar{c}}(\Lambda)\propto\Lambda^{2\epsilon}Z_A(\Lambda)^{-2}$. Substituting
Eq.~\eqref{eq:(2.12)} into the BRST WT identity~\eqref{eq:(2.10)} and writing
$S_\Lambda=S_\Lambda[A,\Bar{\psi},\psi]+S_\Lambda^{\mathrm{FP}}$, where
$S_\Lambda[A,\Bar{\psi},\psi]$ depends only on~$A$, $\Bar{\psi}$, and~$\psi$, we
obtain the gauge WT identity
\begin{align}
   &k_\mu\frac{\delta S_\Lambda}{\delta A_\mu(k)}
   +\frac{Z_{\Bar{c}}(\Lambda)}{\xi_0}\mathrm{e}^{\alpha_0(1/\Lambda^2+t)k^2}k^2k_\mu
   \left[A_\mu(-k)+\frac{1}{\Lambda^2}\frac{\delta S_\Lambda}{\delta A_\mu(k)}
   \right]
\notag\\
   &\qquad{}
   -\Lambda^\epsilon Z_A(\Lambda)^{-1}\int_p\,\biggl[
   \Bar{\psi}(-p-k)\frac{\delta}{\delta\Bar{\psi}(-p)}S_\Lambda
   -\psi(p)\frac{\delta}{\delta\psi(p+k)}S_\Lambda
   \biggr]
   =0.
\label{eq:(2.13)}
\end{align}
This identity is linear in the Wilson action~$S_\Lambda$, and it implies that,
under the transformation\footnote{%
Here, we have taken the limit~$\Lambda_0\to\infty$, so that $t=1/\Lambda^2$
by~Eq.~\eqref{eq:(2.7)}.}
\begin{align}
   \delta A_\mu(k)
   &=\left(1
   +\frac{Z_{\Bar{c}}(\Lambda)}{\xi_0}\mathrm{e}^{2\alpha_0k^2/\Lambda^2}
   \frac{k^2}{\Lambda^2}
   \right)
   ik_\mu\chi(k),&&
\notag\\
   \delta\psi(p)&=i\Lambda^\epsilon Z_A(\Lambda)^{-1}\int_k\chi(k)\psi(p-k),&
   \delta\Bar{\psi}(-p)&=-i\Lambda^\epsilon Z_A(\Lambda)^{-1}
   \int_k\chi(k)\Bar{\psi}(-p-k),
\label{eq:(2.14)}
\end{align}
the Wilson action changes by
\begin{equation}
   \delta
   S_\Lambda[A,\Bar{\psi},\psi]
   =-\frac{Z_{\Bar{c}}(\Lambda)}{\xi_0}\int_k\,
   \mathrm{e}^{2\alpha_0k^2/\Lambda^2}k^2\chi(k)
   ik_\mu A_\mu(-k).
\label{eq:(2.15)}
\end{equation}
The implication of this gauge WT identity becomes more transparent in terms of
the one-particle-irreducible (1PI) Wilson
action~$\mathit{\Gamma}_\Lambda[\mathcal{A},\Bar{\Psi},\Psi]$~\cite{Sonoda:2022fmk}
defined by
\begin{align}
   \mathit{\Gamma}_\Lambda[\mathcal{A},\Bar{\Psi},\Psi]
   &:=\frac{\Lambda^2}{2}\int d^Dx\,
   \left[\mathcal{A}_\mu(x)-A_\mu(x)\right]^2
   -i\Lambda\int d^Dx\,
   \left[\Bar{\Psi}(x)-\Bar{\psi}(x)\right]\left[\Psi(x)-\psi(x)\right]
\notag\\
   &\qquad{}
   +S_\Lambda[A,\Bar{\psi},\psi],
\label{eq:(2.16)}
\end{align}
where the arguments of the 1PI Wilson action are given by
\begin{align}
   \mathcal{A}_\mu(x)
   &:=A_\mu(x)
   +\frac{1}{\Lambda^2}\frac{\delta S_\Lambda}{\delta A_\mu(x)},&&
\notag\\
   \Psi(x)&:=\psi(x)
   +\frac{i}{\Lambda}\frac{\delta}{\delta\Bar{\psi}(x)}S_\Lambda,&
   \Bar{\Psi}(x)&:=\Bar{\psi}(x)
   -\frac{i}{\Lambda}\frac{\delta}{\delta\psi(x)}S_\Lambda.
\label{eq:(2.17)}
\end{align}
In terms of the 1PI Wilson action, the gauge WT identity~\eqref{eq:(2.13)}
implies that, under
\begin{align}
   \delta\mathcal{A}_\mu(k)&=ik_\mu\chi(k),&&
\notag\\
   \delta\Psi(p)&=
   i\Lambda^\epsilon Z_A(\Lambda)^{-1}\int_k\,\chi(k)\Psi(p-k),&
   \delta\Bar{\Psi}(-p)
   &=-i\Lambda^\epsilon Z_A(\Lambda)^{-1}\int_k\,\chi(k)\Bar{\Psi}(-p-k),
\label{eq:(2.18)}
\end{align}
the 1PI Wilson action changes by
\begin{equation}
   \delta\mathit{\Gamma}_\Lambda[\mathcal{A},\Bar{\Psi},\Psi]
   =-\frac{Z_{\Bar{c}}(\Lambda)}{\xi_0}\int_k\,
   \mathrm{e}^{2\alpha_0k^2/\Lambda^2}k^2\chi(k)
   ik_\mu\mathcal{A}_\mu(-k),
\label{eq:(2.19)}
\end{equation}
which is precisely the gauge variation of the gauge-fixing term,
\begin{equation}
   -\frac{Z_{\Bar{c}}(\Lambda)}{2\xi_0}\int_k\,
   \mathrm{e}^{\alpha_0k^2/\Lambda^2}k_\mu\mathcal{A}_\mu(-k)
   \mathrm{e}^{\alpha_0k^2/\Lambda^2}k_\nu\mathcal{A}_\nu(k).
\label{eq:(2.20)}
\end{equation}

We now introduce the gauge coupling. Since we do not assume any particular form
of the Wilson action, the gauge coupling cannot be defined as the coefficient
of a particular term in it. The natural definition is instead through the gauge
transformation under which the Wilson action is invariant.
Equations~\eqref{eq:(2.18)} and~\eqref{eq:(2.20)} thus lead us to define the
dimensionless renormalized gauge coupling and gauge-fixing parameter by
\begin{equation}
   e_\tau:=Z_A(\Lambda)^{-1},\qquad
   \frac{1}{\xi_\tau}:=\frac{Z_{\Bar{c}}(\Lambda)}{\xi_0}\propto
   \frac{\Lambda^{2\epsilon}Z_A(\Lambda)^{-2}}{\xi_0},
\label{eq:(2.21)}
\end{equation}
where $\tau$ parametrizes the scale logarithmically
as~$\Lambda=\mu\mathrm{e}^{-\tau}$ with an arbitrary fixed mass scale~$\mu$;
$\tau$ increases toward the infrared~(IR). Then,
\begin{equation}
   \delta\mathit{\Gamma}_\Lambda[\mathcal{A},\Bar{\Psi},\Psi]
   =\delta
   \left(-\frac{1}{2\xi_\tau}\int_k\,
   \mathrm{e}^{\alpha_0k^2/\Lambda^2}k_\mu\mathcal{A}_\mu(-k)
   \mathrm{e}^{\alpha_0k^2/\Lambda^2}k_\nu\mathcal{A}_\nu(k)\right),
\label{eq:(2.22)}
\end{equation}
under
\begin{align}
   \delta\mathcal{A}_\mu(k)&=ik_\mu\chi(k),&&
\notag\\
   \delta\Psi(p)&=
   i\Lambda^\epsilon e_\tau\int_k\,\chi(k)\Psi(p-k),&
   \delta\Bar{\Psi}(-p)
   &=-i\Lambda^\epsilon e_\tau\int_k\,\chi(k)\Bar{\Psi}(-p-k).
\label{eq:(2.23)}
\end{align}
Apart from the effect of the gauge-fixing term in~Eq.~\eqref{eq:(2.22)}, whose
form is exactly known, the 1PI Wilson
action~$\mathit{\Gamma}_\Lambda[\mathcal{A},\Bar{\Psi},\Psi]$ is thus manifestly
invariant under the $U(1)$ gauge transformation~\eqref{eq:(2.23)} with the
gauge coupling~$e_\tau$. This manifest gauge invariance of the 1PI Wilson action
is a remarkable feature of the GFERG for $U(1)$ gauge theory and has been
crucial in our series of
works~\cite{Nagao:2026vaf,Nagao:2026gbq,Nagao:2026uxd,Nagao:2026ozv}.

We define the anomalous dimension~$\gamma_A$ of the gauge field by
\begin{equation}
   -\Lambda\frac{d}{d\Lambda}\ln Z_A(\Lambda)=\gamma_A,
\label{eq:(2.24)}
\end{equation}
where $Z_A(\Lambda)$ is fixed by a wave-function normalization condition in the
Wilson action, which we specify in~Eq.~\eqref{eq:(3.12)} below. We then obtain
from~Eq.~\eqref{eq:(2.21)}
\begin{equation}
   \frac{d}{d\tau}e_\tau=-\gamma_A e_\tau,\qquad
   \frac{d}{d\tau}\xi_\tau=2(\epsilon+\gamma_A)\xi_\tau.
\label{eq:(2.25)}
\end{equation}
These relations hold without any truncation of the Wilson action; they follow
simply from the definitions of the couplings through the gauge transformation.
In particular, the $\beta$~function of the gauge coupling,
$\beta(e_\tau):=\Lambda de_\tau/d\Lambda=-de_\tau/d\tau$, is given by
\begin{equation}
   \beta(e_\tau)=\gamma_Ae_\tau.
\label{eq:(2.26)}
\end{equation}
The running of the gauge coupling is thus determined solely by the anomalous
dimension of the gauge field. Equation~\eqref{eq:(2.25)} shows that a fixed
point with~$e_*\neq0$ requires~$\gamma_A^*=0$, and, at a fixed point
with~$e_*=0$, the scaling eigenvalue of the gauge coupling is
exactly~$-\gamma_A^*$.

Next, we consider correlation functions of the gauge field. For this, we
introduce the generating functional
\begin{align}
   &\mathcal{Z}[j]
\notag\\
   &:=\int[dA][d\psi][d\Bar{\psi}]\,\mathrm{e}^{S_\Lambda[A,\Bar{\psi},\psi]}
   \exp\left[-\frac{1}{2\Lambda^2}\int d^Dx\,
   \frac{\delta^2}{\delta A_\mu(x)\delta A_\mu(x)}\right]
   \exp\left[\int d^Dx\,j_\mu(x)A_\mu(x)\right].
\label{eq:(2.27)}
\end{align}
Here, we have introduced the source only for the gauge field, and we have
suppressed the FP ghosts, which decouple. Substituting Eq.~\eqref{eq:(2.1)} and
integrating over $A$, $\psi$, and~$\Bar{\psi}$, we find that the Gaussian
factors in~Eq.~\eqref{eq:(2.1)} are canceled by the differential operator
in~Eq.~\eqref{eq:(2.27)}, and
\begin{equation}
   \mathcal{Z}[j]
   =\int[dA][d\psi][d\Bar{\psi}]\,\mathrm{e}^{S[A,\Bar{\psi},\psi]}
   \exp\left[\int d^Dx\,j_\mu(x)\Lambda^{-\epsilon}Z_A(\Lambda)
   A_\mu(t,x)\right].
\label{eq:(2.28)}
\end{equation}
Differentiating twice with respect to the source~$j_\mu$, we obtain the
\emph{exact\/} relation
\begin{equation}
   \left\langle A_\mu(k)A_\nu(p)\right\rangle_{S_\Lambda}
   -\frac{1}{\Lambda^2}\delta_{\mu\nu}\delta(p+k)
   =\Lambda^{-2\epsilon}Z_A(\Lambda)^2
   \left\langle A_\mu(t,k)A_\nu(t,p)\right\rangle_S.
\label{eq:(2.29)}
\end{equation}
The left-hand side is the two-point function computed with the Wilson
action~$S_\Lambda$, and the right-hand side is that of the flowed gauge field in
the bare theory~$S$. This is a general property of the GFERG: correlation
functions computed with the Wilson action~$S_\Lambda$ coincide with those of the
flowed fields computed with the bare action~$S$, up to contact
terms~\cite{Sonoda:2019ibh,Sonoda:2025tyu}; the cutoff~$\Lambda$ of the former
and the flow time~$t$ in the latter are related by~Eq.~\eqref{eq:(2.7)}. This
observation provides an intuitive
understanding~\cite{Sonoda:2019ibh,Sonoda:2020vut} of why composite operators
of flowed fields, at least those at a common flow time, are rendered UV finite
by the wave-function renormalization of the flowed elementary fields
alone~\cite{Luscher:2011bx,Luscher:2013cpa}, because the Wilson action has a UV
cutoff~$\Lambda$.

In the $U(1)$ theory, the gradient flow equation for the gauge field
in~Eq.~\eqref{eq:(2.3)} is linear and is solved exactly in momentum space as
\begin{equation}
   A_\mu(t,k)
   =\left[\mathrm{e}^{-tk^2}P_{\mu\nu}^T(k)+\mathrm{e}^{-\alpha_0tk^2}P_{\mu\nu}^L(k)
   \right]A_\nu(k),
\label{eq:(2.30)}
\end{equation}
where
\begin{equation}
   P_{\mu\nu}^T(k):=\delta_{\mu\nu}-\frac{k_\mu k_\nu}{k^2},\qquad
   P_{\mu\nu}^L(k):=\frac{k_\mu k_\nu}{k^2}.
\label{eq:(2.31)}
\end{equation}
This linearity is also crucial for our argument.

Although we have so far considered explicitly a system consisting of the $U(1)$
gauge field and a Dirac fermion field, the above construction applies with
little change when other fields and interactions are present.
In~Eq.~\eqref{eq:(2.1)}, one adds the Gaussian factors for the new fields and
replaces the bare action accordingly. The gradient flow
equations~\eqref{eq:(2.3)}, supplemented by those for the new fields, are not
affected by the other fields and interactions (as long as spacetime is flat);
in particular, the gradient flow equation of the $U(1)$ gauge field remains
unchanged. The gauge symmetry expressed by~Eqs.~\eqref{eq:(2.22)}
and~\eqref{eq:(2.23)} also holds unchanged, once the gauge transformations of
the new fields are included. Therefore, the relations~\eqref{eq:(2.25)},
\eqref{eq:(2.29)}, and~\eqref{eq:(2.30)}, on which the following arguments are
based, hold without modification.

\section{The $\beta$~function and the effective charge of the bare theory}
\label{sec:3}
\subsection{Spectral representation of the transverse propagator}
\label{sec:3.1}
We define the transverse parts of the two-point functions
in~Eq.~\eqref{eq:(2.29)} by
\begin{align}
   \left.\left\langle A_\mu(k)A_\nu(p)\right\rangle_{S_\Lambda}\right|_T
   &:=P_{\mu\nu}^T(k)\Lambda^{-2}G_\tau(k^2/\Lambda^2)\delta(k+p),
\notag\\
   \left.\left\langle A_\mu(k)A_\nu(p)\right\rangle_S\right|_T
   &:=P_{\mu\nu}^T(k)D_T(k^2)\delta(k+p),
\label{eq:(3.1)}
\end{align}
where $G_\tau(x)$, with $x:=k^2/\Lambda^2$, is the two-point function in the
dimensionless formulation of the GFERG, which depends on~$\tau$ through the
Wilson action at the scale~$\Lambda=\mu\mathrm{e}^{-\tau}$, and $D_T(k^2)$ is the
transverse gauge field propagator of the bare theory.
Equations~\eqref{eq:(2.29)} and~\eqref{eq:(2.30)} give the exact relation
\begin{equation}
   G_\tau(x)-1=\Lambda^{2-2\epsilon}Z_A(\Lambda)^2\mathrm{e}^{-2tk^2}D_T(k^2),
\label{eq:(3.2)}
\end{equation}
where $t=1/\Lambda^2-1/\Lambda_0^2$ by~Eq.~\eqref{eq:(2.7)}.

Equation~\eqref{eq:(3.2)} holds for any normalization of the field variable of
the Wilson action, i.e., for any choice of~$Z_A(\Lambda)$. We fix the
normalization in~Sect.~\ref{sec:3.2}, after showing that $D_T$ has a spectral
representation without subtractions, which guarantees that our normalization
condition can be imposed.

From~Eq.~\eqref{eq:(3.1)}, the two-point function of the field strength in the
bare theory is given by
\begin{equation}
   \left\langle F_{\mu\nu}(k)F_{\rho\sigma}(p)\right\rangle_S
   =T_{\mu\nu,\rho\sigma}(k)D_T(k^2)\delta(k+p),
\label{eq:(3.3)}
\end{equation}
where
\begin{equation}
   T_{\mu\nu,\rho\sigma}(k)
   :=k_\mu k_\rho\delta_{\nu\sigma}-k_\mu k_\sigma\delta_{\nu\rho}
   -k_\nu k_\rho\delta_{\mu\sigma}+k_\nu k_\sigma\delta_{\mu\rho}.
\label{eq:(3.4)}
\end{equation}
The longitudinal part of the gauge potential does not contribute
to~Eq.~\eqref{eq:(3.3)}. Since $F_{\mu\nu}$ is gauge invariant in the $U(1)$
theory, the transverse gauge field propagator~$D_T$ is a physical quantity; it
is determined by the two-point function of~$F_{\mu\nu}$ at separated points up
to a polynomial in~$k^2$, i.e., up to contact terms. This fact is essential for
our argument; it does not hold in the presence of gravity, where the $U(1)$
field strength~$F_{\mu\nu}$ is not invariant under diffeomorphisms. We say that
the gauge boson propagates if $D_T$ is not a polynomial in~$k^2$, i.e., if the
two-point function of~$F_{\mu\nu}$ is not a pure contact term.

We now state our assumption.
\begin{condition}[Unitarity]
\label{cond:1}
The Schwinger functions of~$F_{\mu\nu}$ in the continuum limit of the bare theory
satisfy the Osterwalder--Schrader (OS)
axioms~\cite{Osterwalder:1973dx,Osterwalder:1974tc}, in particular reflection
positivity.
\end{condition}
Here, the continuum limit is the limit~$\Lambda_0\to\infty$ of the bare theory
with the bare parameters tuned so that the Wilson action at any fixed~$\Lambda$
has a limit; it defines the theory along a renormalized trajectory or, if the
bare parameters lie on a critical surface, the theory at a fixed point. Since
reflection positivity is preserved under such limits, Condition~\ref{cond:1}
holds if the regularized bare theory is reflection positive, as is, e.g.,
lattice gauge theory with the Wilson plaquette
action~\cite{Osterwalder:1977pc}; this is, however, not necessary, and
Condition~\ref{cond:1} may hold in the continuum limit even if the regularized
theory is not reflection positive. In what follows, $D_T$ denotes the
transverse propagator in the continuum limit. Accordingly, our statements below
concern renormalized trajectories and fixed points in the continuum limit; we
make no claim about the flow with a finite~$\Lambda_0$, for which the bare
theory need not be reflection positive.

By the OS reconstruction theorem, Condition~\ref{cond:1} provides a Hilbert
space with a positive-definite inner product and a unitary representation of
the Poincar\'e group that satisfies the spectral condition. We insert a
complete set of states into the Wightman two-point function of~$F_{\mu\nu}$.
In~$D\geq3$, the Bianchi identity~$\partial_{[\lambda}F_{\mu\nu]}=0$ implies that
only spin-one states contribute, and Lorentz covariance leaves a single scalar
spectral function. Rotating back to Euclidean space, we obtain the spectral
representation (here, $s:=k^2$)
\begin{align}
   &\left\langle F_{\mu\nu}(k)F_{\rho\sigma}(p)\right\rangle_S
\notag\\
   &=T_{\mu\nu,\rho\sigma}(k)
   \left\{
   P(s)+\frac{Z}{s}
   +\int_0^\infty d\sigma^2\,\rho(\sigma^2)
   \left[\frac{1}{s+\sigma^2}-\theta(\sigma^2-M^2)Q_{\sigma^2}(s)\right]
   \right\}\delta(k+p),
\label{eq:(3.5)}
\end{align}
where $Z\geq0$ is the massless contribution, and $\rho(\sigma^2)\geq0$ is the
spectral function for~$\sigma^2>0$, which may contain delta functions
corresponding to massive one-particle states. The polynomial~$P(s)$ represents
contact terms, and the polynomial~$Q_{\sigma^2}(s)$ provides the subtractions
necessary for convergence at large~$\sigma^2$; $M$ is an arbitrary mass scale,
and changing it changes the right-hand side only by a polynomial in~$s$. The
positivity and local finiteness of the spectral measure imply
$\int_0^{M^2}d\sigma^2\,\rho(\sigma^2)<\infty$, while temperedness ensures
polynomial boundedness in the UV. For the spectral representation in general,
see, e.g., Sect.~10.7 of Ref.~\cite{Weinberg:1995mt}.\footnote{%
In our normalization, the gauge coupling is absorbed into the gauge potential,
and, unlike in the canonical normalization, $Z$ is not bounded from above by
unity.} For completeness, we present the derivation of~Eq.~\eqref{eq:(3.5)},
including these properties, in~Appendix~\ref{sec:B}. Comparing this
with~Eq.~\eqref{eq:(3.3)}, we have
\begin{equation}
   D_T(s)=P(s)+\frac{Z}{s}
   +\int_0^\infty d\sigma^2\,\rho(\sigma^2)
   \left[\frac{1}{s+\sigma^2}-\theta(\sigma^2-M^2)Q_{\sigma^2}(s)\right].
\label{eq:(3.6)}
\end{equation}

Here and in the following, $D$ is an integer with~$D\geq3$. The
restriction~$D\geq3$ is essential. In~$D=2$, $F_{\mu\nu}=\epsilon_{\mu\nu}\phi$
with a pseudoscalar~$\phi$, and the Bianchi identity imposes no constraint;
reflection positivity then implies only the scalar unitarity
bound~$\Delta_\phi\geq0$, i.e., $\Delta_A\geq-1$, instead
of~$\Delta_A\geq(D-2)/2=0$. The results below therefore do not hold in general
in~$D=2$; for instance, a field strength proportional to a scalar primary
operator of dimension~$0<\Delta_\phi<1$ in a unitary two-dimensional conformal
field theory would have~$\Delta_A<0$ (see also Appendix~\ref{sec:B}). The
argument can be formally continued to noninteger~$D>2$, but
Condition~\ref{cond:1} is then not available: field theories in noninteger
dimensions are in general not unitary, containing states of negative
norm~\cite{Hogervorst:2015akt}.

We say that the gauge field is \emph{free} if~$\rho=0$, i.e.,
$D_T(s)=P(s)+Z/s$. This is equivalent to each of the following statements.
\begin{itemize}
\item[(a)] The operator equation~$\partial_\mu F_{\mu\nu}=0$ holds. Since
$\langle\partial_\mu F_{\mu\nu}(k)\partial_\rho F_{\rho\sigma}(p)\rangle_S=
(k^2)^2P_{\nu\sigma}^T(k)D_T(k^2)\delta(k+p)$, $\rho=0$ means that the two-point
function of~$\partial_\mu F_{\mu\nu}$ is a pure contact term. For a test
function~$f$ supported in the region~$x_0>0$, the norm of the
state~$\partial_\mu F_{\mu\nu}(f)\lvert0\rangle$, which is given by the two-point
function at separated points, then vanishes, and the Reeh--Schlieder
theorem~\cite{Reeh:1961ujh,Streater:1989vi} implies the operator equation
$\partial_\mu F_{\mu\nu}(x)=0$. Conversely, this operator equation makes
$(k^2)^2D_T(k^2)$ a polynomial, which requires~$\rho=0$.
\item[(b)] The gauge field has no source. For correlation functions with
gauge-invariant operators at separated points, the Schwinger--Dyson equation of
the bare theory gives
\begin{equation}
   \partial_\mu F_{\mu\nu}\propto\mathcal{J}_\nu,\qquad
   \mathcal{J}_\nu:=J_\nu+\partial_\mu M_{\mu\nu},
\label{eq:(3.7)}
\end{equation}
where $J_\nu$ is the $U(1)$ Noether current of the charged matter fields, and
$M_{\mu\nu}=-M_{\nu\mu}$ collects the contributions of the other gauge-invariant
terms that depend on~$F_{\mu\nu}$, such as the Pauli term. Hence,
$\partial_\mu F_{\mu\nu}=0$ means that either the total source vanishes,
$\mathcal{J}_\nu=0$, or the coupling of the gauge field to it vanishes. In
either case, the gauge field couples to no other degree of freedom.
\item[(c)] In~$D=4$, the correlation functions of~$F_{\mu\nu}$ are those of a
free field. The operator equation~$\partial_\mu F_{\mu\nu}=0$, together with the
divergence of the Bianchi identity, implies $\partial^2F_{\mu\nu}=0$, so that the
two-point function of~$F_{\mu\nu}$ is that of a free massless field, and
$F_{\mu\nu}$ is a free field by the Jost--Schroer theorem and its extension to
zero-mass fields~\cite{Federbush:1960zz,Pohlmeyer:1969jx}.
\end{itemize}

We next note the form of~$D_T$ at a fixed point, which we use below. At a fixed
point, $G_\tau=G_*$ and~$\gamma_A=\gamma_A^*$ do not depend on~$\tau$, so that
$Z_A(\Lambda)=Z_A(\mu)(\mu/\Lambda)^{\gamma_A^*}$ by~Eq.~\eqref{eq:(2.24)}, with
any normalization condition under which the fixed point is approached
regularly. Equation~\eqref{eq:(3.2)} with~$\Lambda_0\to\infty$
and~$s=x\Lambda^2$ gives $[G_*(x)-1]\mathrm{e}^{2x}x^{1-\epsilon-\gamma_A^*}
=Z_A(\mu)^2\mu^{2\gamma_A^*}s^{1-\epsilon-\gamma_A^*}D_T(s)$. Since the left-hand side
depends only on~$x$ and the right-hand side only on~$s$, with~$\Lambda$
arbitrary, both are equal to a constant~$c_*$, and we have\footnote{%
At a fixed point with~$e_*=0$, $D_T$ vanishes in our normalization, in which
the gauge coupling is absorbed into the gauge potential; Eq.~\eqref{eq:(3.8)}
should then be understood for the renormalized field~$Z_A(\mu)A_\mu$, whose
transverse propagator~$Z_A(\mu)^2D_T(s)=c_*\mu^{-2\gamma_A^*}s^{\epsilon+\gamma_A^*-1}$
is finite.}
\begin{equation}
   D_T(s)=c_*Z_A(\mu)^{-2}\mu^{-2\gamma_A^*}s^{\epsilon+\gamma_A^*-1},
\label{eq:(3.8)}
\end{equation}
i.e., the scaling dimension of the gauge potential at the fixed point
is~$\Delta_A=1+\gamma_A^*$.

The contact terms~$P(s)$ and the subtractions~$Q_{\sigma^2}(s)$
in~Eq.~\eqref{eq:(3.6)} are in fact absent: on any renormalized trajectory
along which the gauge boson propagates, $D_T$ has the unsubtracted spectral
representation
\begin{equation}
   D_T(s)=\frac{Z}{s}+\int_0^\infty d\sigma^2\,\frac{\rho(\sigma^2)}{s+\sigma^2}.
\label{eq:(3.9)}
\end{equation}
To show this, we first note that $D_T(s)\to0$ as~$s\to\infty$. A renormalized
trajectory along which the gauge boson propagates emanates from a fixed point
with~$\epsilon+\gamma_A^*<1$. Indeed, if~$e_*\neq0$, $\gamma_A^*=0$
by~Eq.~\eqref{eq:(2.25)}. If~$e_*=0$ and~$\gamma_A^*>0$, the gauge coupling is
irrelevant, and the trajectory stays in the subspace~$e_\tau=0$, which contains
all the relevant directions; along it, $D_T=0$ by Eq.~\eqref{eq:(3.2)}, and the
gauge boson does not propagate. Hence $\gamma_A^*\leq0$ for the trajectories
under consideration. In either case, $\epsilon+\gamma_A^*\leq\epsilon<1$. At
large~$s$, $D_T(s)$ then approaches the fixed-point form~\eqref{eq:(3.8)}, up
to logarithmic corrections due to marginal directions, and vanishes
as~$s\to\infty$. Next, let $n$ be an integer larger than the degrees of~$P(s)$
and~$Q_{\sigma^2}(s)$ in~Eq.~\eqref{eq:(3.6)}, and take the $n$th finite
difference with a step~$h>0$, which annihilates these polynomials.\footnote{%
Writing~$\Delta_hf(s):=f(s+h)-f(s)$, the left-hand side
of~Eq.~\eqref{eq:(3.10)} is~$(-1)^n\Delta_h^nD_T(s)$. Since
$\Delta_hs^k=khs^{k-1}+O(s^{k-2})$, each difference lowers the degree of a
polynomial by one, and $\Delta_h^n$ annihilates any polynomial of degree less
than~$n$. The subtraction polynomial~$Q_{\sigma^2}(s)$ is of degree~$N-1$ in~$s$
for every~$\sigma^2$ (see Appendix~\ref{sec:B}). Since $\Delta_h^n$ is a finite
sum acting on~$s$, it can be applied to the integrand of~Eq.~\eqref{eq:(3.6)}
at each~$\sigma^2$; for~$n\geq N$, this removes~$Q_{\sigma^2}(s)$ and leaves the
$n$th difference of~$1/(s+\sigma^2)$, which, by the partial-fraction identity
$\sum_{j=0}^n(-1)^j\binom{n}{j}(a+jh)^{-1}=n!h^n/\prod_{j=0}^n(a+jh)$
with~$a=s+\sigma^2$, gives the integrand on the right-hand side
of~Eq.~\eqref{eq:(3.10)}. We thank Codex (OpenAI) for suggesting this
argument.} We obtain
\begin{equation}
   \sum_{j=0}^n(-1)^j\binom{n}{j}D_T(s+jh)
   =\int_{[0,\infty)}d\mu(\sigma^2)\,\frac{1}{s+\sigma^2}
   \prod_{j=1}^n\frac{jh}{s+\sigma^2+jh},
\label{eq:(3.10)}
\end{equation}
where $d\mu(\sigma^2):=Z\delta(\sigma^2)d\sigma^2+\rho(\sigma^2)d\sigma^2$ is a
positive measure; the integral converges, since the integrand decreases
as~$(\sigma^2)^{-n-1}$ at large~$\sigma^2$ and $\rho$ is polynomially bounded.
As~$h\to\infty$, the left-hand side tends to~$D_T(s)$, since $D_T(s+jh)\to0$
for~$j\geq1$, whereas each factor~$jh/(s+\sigma^2+jh)$ on the right-hand side
increases monotonically to unity. The monotone convergence theorem thus gives
Eq.~\eqref{eq:(3.9)}, including the finiteness of the integral. Note that
only~$D_T(s)\to0$ as~$s\to\infty$ is used, irrespective of the rate of
decrease. In terms of~Eq.~\eqref{eq:(3.6)}, the gauge boson propagates if and
only if~$Z>0$ or~$\rho\neq0$; Eq.~\eqref{eq:(3.9)} then gives~$sD_T(s)>0$ for
all~$s>0$, which we use in the next subsection.

\subsection{Gauge coupling as the effective charge and the $\beta$~function}
\label{sec:3.2}
In the ERG, the normalization of the field variable, and hence~$Z_A(\Lambda)$
and~$\gamma_A$, is fixed by a normalization condition, which is a matter of
choice:\footnote{%
An interesting possible choice is
$\int_0^\infty dx\,x^{D/2}[G_\tau(x)-1]\equiv2^{-D/2}\Gamma(D/2)$,
with which, for~$\Lambda_0\to\infty$ (so that $t=1/\Lambda^2$),
\begin{equation}
   e_\tau^2=\frac{(8\pi)^{D/2}}{2(D-1)}
   t^2\left\langle F_{\mu\nu}(t,x)F_{\mu\nu}(t,x)\right\rangle_S.
\label{eq:(3.11)}
\end{equation}
This is nothing but the gradient flow scheme for the renormalized gauge
coupling in~Ref.~\cite{Luscher:2010iy}.} different conditions are related by
$\tau$-dependent rescalings of the field variable and describe the same
physics. We adopt the condition that the dimensionless two-point function
at~$k^2=\Lambda^2$ is fixed,
\begin{equation}
   G_\tau(1)=1+\mathrm{e}^{-2}\qquad\text{for all~$\tau$}.
\label{eq:(3.12)}
\end{equation}
By Eq.~\eqref{eq:(3.2)}, this condition can be imposed whenever
$D_T(\Lambda^2)>0$, which is the case if the gauge boson propagates, as shown
in~Sect.~\ref{sec:3.1}; the value~$\mathrm{e}^{-2}$ is chosen for convenience.
With~$e_\tau=Z_A(\Lambda)^{-1}$, Eqs.~\eqref{eq:(3.2)} and~\eqref{eq:(3.12)} give
\begin{equation}
   e_\tau^2=\Lambda^{-2\epsilon}\Lambda^2D_T(\Lambda^2)
   \mathrm{e}^{2\Lambda^2/\Lambda_0^2}.
\label{eq:(3.13)}
\end{equation}
In~$D=4$ and for~$\Lambda\ll\Lambda_0$, the squared gauge coupling~$e_\tau^2$ is
thus the effective charge~$sD_T(s)$ of the bare theory at~$s=\Lambda^2$, i.e.,
the quantity introduced by Gell-Mann and Low~\cite{Gell-Mann:1954yli}; recall
that, in the bare variables, the gauge coupling is absorbed into the gauge
potential. In~$D\neq4$, $e_\tau^2$ is the effective charge made dimensionless
with~$\Lambda$. Since Eq.~\eqref{eq:(3.12)} fixes only~$Z_A(\Lambda)^2$, and
the sign of~$e_\tau$ can be reversed by~$A_\mu\to-A_\mu$, we take~$e_\tau>0$
without loss of generality. Taking the logarithmic derivative
of~Eq.~\eqref{eq:(3.13)} with respect to~$\Lambda$, we obtain for the
$\beta$~function~$\beta(e_\tau)=\gamma_Ae_\tau$
\begin{equation}
   \frac{\beta(e_\tau)}{e_\tau}+\epsilon
   =\gamma_A(\tau)+\epsilon
   =\left.\frac{d\ln[sD_T(s)]}{d\ln s}\right|_{s=\Lambda^2}
   +\frac{2\Lambda^2}{\Lambda_0^2}.
\label{eq:(3.14)}
\end{equation}
The $\beta$~function of the gauge coupling in the GFERG with the normalization
condition~\eqref{eq:(3.12)} is thus given by the logarithmic slope of the
effective charge of the bare theory, up to the last term, which reflects the
finite UV cutoff and vanishes in the continuum limit~$\Lambda_0\to\infty$. This
relation is exact; no truncation or approximation of the Wilson action has been
made. With another normalization condition, such as the canonical normalization
of the kinetic term (Appendix~\ref{sec:A}), $\mathrm{e}^{-2}$
in~Eq.~\eqref{eq:(3.12)} is replaced by a $\tau$-dependent quantity,
$G_\tau(1)-1=:\mathrm{e}^{-2}\mathcal{G}_\tau$. Then $e_\tau^2$
in~Eq.~\eqref{eq:(3.13)} is divided by~$\mathcal{G}_\tau$, and the right-hand
side of~Eq.~\eqref{eq:(3.14)} acquires the
term~$\frac{1}{2}d\ln\mathcal{G}_\tau/d\tau$; this dependence on the
normalization choice, however, vanishes at a fixed point, as expected. We thus
have our main theorem.

\begin{theorem}
\label{thm:flow}
In $U(1)$ gauge theory in $D\geq3$~dimensions, consider a renormalized
trajectory of the GFERG flow along which the theory satisfies
Condition~\ref{cond:1} and the gauge boson propagates. Then, with the
normalization condition~\eqref{eq:(3.12)}, the $\beta$~function of the gauge
coupling satisfies, at every scale,
\begin{equation}
   \beta(e_\tau)\geq-\epsilon e_\tau,\qquad\text{i.e.,}\qquad
   \gamma_A(\tau)\geq-\epsilon.
\label{eq:(3.15)}
\end{equation}
In particular, in~$D=4$, the $\beta$~function is nonnegative. If the equality
holds at some~$\tau$, the gauge field is free, and then $\gamma_A=-\epsilon$
at every~$\tau$.
\end{theorem}
\begin{proof}
In the continuum limit, Eq.~\eqref{eq:(3.14)} gives
$\gamma_A+\epsilon=d\ln[sD_T(s)]/d\ln s$ at~$s=\Lambda^2$.
By~Eq.~\eqref{eq:(3.9)},
$sD_T(s)=Z+\int_0^\infty d\sigma^2\,\rho(\sigma^2)s/(s+\sigma^2)>0$, and
\begin{equation}
   \frac{d\ln[sD_T(s)]}{d\ln s}
   =\frac{\displaystyle\int_0^\infty d\sigma^2\,\rho(\sigma^2)
   \frac{s\sigma^2}{(s+\sigma^2)^2}}
   {\displaystyle Z+\int_0^\infty d\sigma^2\,\rho(\sigma^2)\frac{s}{s+\sigma^2}}
   \geq0,
\label{eq:(3.16)}
\end{equation}
since $Z\geq0$ and~$\rho\geq0$. The equality at~$s=\Lambda^2$ requires $\rho=0$
for~$\sigma^2>0$, i.e., $D_T(s)=Z/s$ with~$Z>0$. The gauge field is then free,
and Eq.~\eqref{eq:(3.14)} gives~$\gamma_A=-\epsilon$ at every~$\tau$.
\end{proof}

Equation~\eqref{eq:(3.16)} expresses the familiar fact that the effective
charge defined through the photon propagator increases monotonically toward
short distances~\cite{Kallen:1952zz,Gell-Mann:1954yli}. What is new is
Eq.~\eqref{eq:(3.14)}: it identifies the logarithmic slope of the effective
charge with the $\beta$~function that governs the Wilsonian flow of the gauge
coupling, at an arbitrary scale and without any truncation of the Wilson
action. Theorem~\ref{thm:flow} is thus the ERG counterpart of this classic
observation.

The following corollary of Theorem~\ref{thm:flow} requires only the unitarity
of the fixed-point theory.
\begin{corollary}
\label{thm:1}
In $U(1)$ gauge theory in $D\geq3$ dimensions, consider a fixed point of the
GFERG flow at which the theory satisfies Condition~\ref{cond:1} and the gauge
boson propagates. Then the anomalous dimension of the gauge field satisfies
\begin{equation}
   \gamma_A^*\geq-\epsilon,
\label{eq:(3.17)}
\end{equation}
or, equivalently, $\Delta_A\geq(D-2)/2$. The equality holds if and only if the
gauge field is free.
\end{corollary}
\begin{proof}
A fixed point is a trivial renormalized trajectory, and Eq.~\eqref{eq:(3.17)}
is the special case of Eq.~\eqref{eq:(3.15)} with~$\gamma_A=\gamma_A^*$;
if~$\epsilon+\gamma_A^*\geq1$, so that Eq.~\eqref{eq:(3.9)} need not hold,
Eq.~\eqref{eq:(3.17)} is satisfied trivially.
\end{proof}

We emphasize that, in proving Theorem~\ref{thm:flow} and Corollary~\ref{thm:1},
neither conformal invariance nor the assumption that $F_{\mu\nu}$ is a primary
operator is used; reflection positivity suffices. (Conformal invariance will be
assumed in~Sect.~\ref{sec:4.3} to study the nature of fixed points with a
nonzero gauge coupling.)

Corollary~\ref{thm:1} is closely related to the unitarity bounds of conformal
field theory. In~$D=4$, if the fixed point is conformally invariant
and~$F_{\mu\nu}$ is a primary operator, Eq.~\eqref{eq:(3.17)} is equivalent to
the unitarity bound~$\Delta_F\geq2$ on the scaling
dimension~$\Delta_F=\Delta_A+1$ of the field strength, which is saturated only
by a free field~\cite{Mack:1975je}. Our derivation does not rely on those
assumptions, and this is not merely a technical point: in~4D, it has not been
established nonperturbatively that scale invariance implies conformal
invariance in a unitary theory (see, e.g., Ref.~\cite{Nakayama:2013is}), and,
in~$D\neq4$, the free Maxwell theory, which saturates Eq.~\eqref{eq:(3.17)}, is
scale invariant but not conformally invariant~\cite{El-Showk:2011xbs}. More
importantly, a bound on the scaling dimension alone does not constrain the RG
flow of the gauge coupling. It is the exact relation~\eqref{eq:(2.25)}, the
Wilsonian counterpart of the familiar statement that the renormalization of the
electric charge is determined solely by that of the photon field (because of
the Ward identity~$Z_1=Z_2$), that converts the bound into a statement about
the $\beta$~function of the gauge coupling.

From the viewpoint of generalized global symmetries~\cite{Gaiotto:2014kfa}, the
Bianchi identity expresses the conservation of the two-form
current~$\Tilde{F}_{\mu\nu}=\frac{1}{2}\epsilon_{\mu\nu\rho\sigma}F_{\rho\sigma}$ of
the magnetic $U(1)$ one-form symmetry, and the operator
equation~$\partial_\mu F_{\mu\nu}=0$ in the equality case of
Corollary~\ref{thm:1} states that the electric one-form symmetry, under which
Wilson lines are charged, is also exact. In a unitary conformal field theory
in~4D, Hofman and Iqbal showed that a conserved two-form current is necessarily
realized by the free Maxwell theory and that a conformal field theory cannot
have both a conserved magnetic flux and dynamical electric
charges~\cite{Hofman:2018lfz}. Corollary~\ref{thm:1} may be regarded as a
counterpart of this result that does not assume conformal invariance and that,
through Eq.~\eqref{eq:(2.25)}, is tied to the RG flow of the gauge coupling.

In~$D<4$, Theorem~\ref{thm:flow} and Corollary~\ref{thm:1} give
only~$\beta(e_\tau)\geq-\epsilon e_\tau$, where $-\epsilon<0$; the gauge coupling
can increase toward the IR and can be relevant at a fixed point with~$e_*=0$.
Indeed, at the Gaussian fixed point, $\gamma_A^*=-\epsilon$ and the gauge field
is free. At the IR fixed point of QED in~$D=3$ obtained in the large-$N_f$
approximation~\cite{Nagao:2026vaf,Nagao:2026gbq}, $\gamma_A^*=0>-\epsilon$, in
accordance with Corollary~\ref{thm:1}.

\section{Consequences in four dimensions}
\label{sec:4}
\subsection{Nonnegativity of the $\beta$~function and classification of fixed points}
\label{sec:4.1}
In~$D=4$ ($\epsilon=0$), Theorem~\ref{thm:flow} states that the
$\beta$~function of the gauge coupling is nonnegative,
$\beta(e_\tau)=\gamma_Ae_\tau\geq0$, at every scale on any unitary renormalized
trajectory, beyond perturbation theory and irrespective of the field content
and the other interactions. The gauge coupling~$e_\tau$ thus never increases
toward the IR, and it strictly decreases unless the gauge field is free. At a
fixed point, Corollary~\ref{thm:1} gives~$\gamma_A^*\geq0$, and fixed points
are classified as follows.

\textit{Fixed points with~$\gamma_A^*>0$.} By Eq.~\eqref{eq:(2.25)}, such a
fixed point has~$e_*=0$. Since the dependence of~$\gamma_A$ on the other
couplings enters Eq.~\eqref{eq:(2.25)} multiplied by~$e_\tau$, the linearized
flow of the gauge coupling is autonomous,
$d\delta e_\tau/d\tau=-\gamma_A^*\delta e_\tau$. The gauge coupling is thus an
irrelevant scaling variable with the scaling eigenvalue~$-\gamma_A^*<0$,
irrespective of the field content and the other interactions.

\textit{Fixed points with~$\gamma_A^*=0$.} This case includes all fixed points
with~$e_*\neq0$. Note that $\gamma_A^*=0$ does not by itself make the gauge
coupling marginal. For~$e_*=0$, its scaling eigenvalue vanishes, so that the
gauge coupling is marginal at linear order, and its fate is determined by the
sign of the $\beta$~function; see Sect.~\ref{sec:4.2}. For~$e_*\neq0$,
$\gamma_A^*=0$ is merely the fixed-point condition, and the linearized flow of
the gauge coupling mixes with that of the other couplings (see
Sect.~\ref{sec:4.3}). In either case, Corollary~\ref{thm:1} implies that the
gauge field is free at the fixed point. In the following, we discuss fixed
points with~$e_*=0$, for which~$\gamma_A^*\geq0$, and those with~$e_*\neq0$,
for which~$\gamma_A^*=0$, in turn.

\subsection{Fixed points with vanishing gauge coupling}
\label{sec:4.2}
At a fixed point with~$e_*=0$, the gauge coupling is irrelevant
if~$\gamma_A^*>0$, as shown in Sect.~\ref{sec:4.1}. If~$\gamma_A^*=0$,
Theorem~\ref{thm:flow} gives $de_\tau/d\tau=-\beta(e_\tau)=-\gamma_Ae_\tau\leq0$:
a small deviation of~$e_\tau$ from~$e_*=0$ never grows toward the IR. The gauge
coupling is thus never marginally relevant; in particular, a $U(1)$ gauge
coupling cannot be asymptotically free. The rate at which $e_\tau$ decreases is
determined by the leading coefficient~$b$ in~$\gamma_A=be_\tau^2+O(e_\tau^4)$,
which we now compute. In the bare action, the gauge potential couples to the
total source~$\mathcal{J}_\nu=J_\nu+\partial_\mu M_{\mu\nu}$
in~Eq.~\eqref{eq:(3.7)}. The inverse propagator therefore takes the
form~$D_T(s)^{-1}=s[e_0^{-2}-\Pi(s)]$, where $e_0$ is the bare gauge coupling,
i.e., $1/e_0^2$ is the coefficient of the kinetic term~$-(1/4)F_{\mu\nu}^2$
in~$S$, and the vacuum polarization~$\Pi$ is given by the transverse part of
the two-point function of~$\mathcal{J}_\nu$ that is one-particle irreducible
with respect to the gauge field. Since $sD_T(s)=e_\tau^2$ at~$s=\Lambda^2$, each
internal gauge-field line carries a factor of order~$e_\tau^2$ near the fixed
point with~$e_*=0$, and thus contributes only at higher order. Neglecting them,
$\Pi$ is given by the connected two-point function of~$\mathcal{J}_\nu$,
including all intermediate states. Equation~\eqref{eq:(3.7)} and the identity
$\partial_\nu\partial_\mu F_{\mu\nu}=0$ imply that $\mathcal{J}_\nu$ is conserved,
$\partial_\nu\mathcal{J}_\nu=0$. The total source~$\mathcal{J}_\nu$ is the
Euclidean counterpart of a Hermitian current in Minkowski space and couples to
the gauge field without a factor of~$i$, so that reflection positivity applies
to it directly, and its spectral function is nonnegative
(Appendix~\ref{sec:B}). Only the part of~$\mathcal{J}_\nu$ with scaling
dimension three at the fixed point, which includes the Noether current~$J_\nu$,
contributes to the logarithm below; the other parts, such
as~$\partial_\mu M_{\mu\nu}$ of higher dimension, give contributions suppressed
by positive powers of~$s$ at low momenta. For the part with scaling dimension
three, scale invariance and current conservation fix its two-point function as
\begin{equation}
   \langle\mathcal{J}_\mu(k)\mathcal{J}_\nu(p)\rangle_S
   =(k^2\delta_{\mu\nu}-k_\mu k_\nu)
   \left[C_J\ln k^2+\mathrm{const.}\right]\delta(k+p),
\label{eq:(4.1)}
\end{equation}
where the constant spectral function~$C_J$ is positive
unless~$\mathcal{J}_\nu=0$; see Appendix~\ref{sec:B} for the derivation,
including the sign. Defining $e_R$ by~$e_R^2=\mu^2D_T(\mu^2)$, we thus have
\begin{equation}
   D_T(s)^{-1}=s\left[e_R^{-2}-C_J\ln(s/\mu^2)+O(e_R^2)\right].
\label{eq:(4.2)}
\end{equation}
Substituting Eq.~\eqref{eq:(4.2)} into~Eq.~\eqref{eq:(3.14)}, we have
$\beta(e_\tau)=C_Je_\tau^3+O(e_\tau^5)$, i.e., $b=C_J$. (For a single free Dirac
fermion, $C_J=1/12\pi^2$; this is the familiar one-loop result.) Since $C_J>0$
unless~$\mathcal{J}_\nu=0$, $e_\tau$ decreases logarithmically toward the IR,
and the flow returns to the fixed point: the gauge coupling is marginally
irrelevant. If~$\mathcal{J}_\nu=0$, $\beta=0$ identically, and the direction of
the gauge coupling is redundant, as in case~(i) of~Sect.~\ref{sec:4.3}.

At any unitary fixed point with~$e_*=0$, the gauge coupling is therefore
irrelevant or marginally irrelevant, unless the gauge field has no source, in
which case its direction is redundant. In all cases, such a fixed point cannot
be the UV fixed point of an interacting $U(1)$ gauge theory.

\subsection{Fixed points with nonzero gauge coupling}
\label{sec:4.3}
At a fixed point with~$e_*\neq0$, $\gamma_A^*=0$ by Eq.~\eqref{eq:(2.25)}, and
the gauge field is free by Corollary~\ref{thm:1}. Let~$\lambda_i$ denote all
the couplings, including~$e_\tau$ itself,
and~$\delta\lambda_i=\lambda_i-\lambda_i^*$ their deviations from the fixed
point. Linearizing Eq.~\eqref{eq:(2.25)} with~$\gamma_A^*=0$, we have
\begin{equation}
   \frac{d}{d\tau}\delta e_\tau
   =-e_*\left(\frac{\partial\gamma_A}{\partial\lambda_i}\right)_*
   \delta\lambda_i.
\label{eq:(4.3)}
\end{equation}
Thus, $e_\tau$ deviates from~$e_*$ only if~$\gamma_A$ changes at linear order
in~$\delta\lambda_i$, i.e., $(\partial\gamma_A/\partial\lambda_i)_*\neq0$. Along
a renormalized trajectory emanating from the fixed point, the nonnegativity of
the $\beta$~function implies that $e_\tau$ decreases from~$e_*$ as~$\tau$
increases toward the IR. In the case with~$e_*=0$, a relevant or marginally
relevant gauge coupling would require $e_\tau$ to increase from zero toward
the IR, which contradicts Theorem~\ref{thm:flow}. In the present case, in
contrast, such a decrease of~$e_\tau$ from~$e_*$ is consistent with
Theorem~\ref{thm:flow}: the effective charge~$\Lambda^2D_T(\Lambda^2)$ may
decrease from a finite value as~$\Lambda$ decreases, which requires only that
the total spectral weight $Z+\int_0^\infty d\sigma^2\,\rho(\sigma^2)$ be finite
and equal to~$e_*^2$. Theorem~\ref{thm:flow} thus does not determine
$(\partial\gamma_A/\partial\lambda_i)_*$. We therefore assume, \emph{for the
present~$e_*\neq0$ case only}, that the fixed point is conformally invariant
and that the free Maxwell sector factorizes, as specified below. Under these
assumptions, we show that $(\partial\gamma_A/\partial\lambda_i)_*=0$ for any
relevant or marginally relevant deformation of the fixed point.

Under conformal invariance, $F_{\mu\nu}$ is a primary operator (an antisymmetric
tensor of scaling dimension two cannot be a descendant, since
$\partial_{[\mu}\partial_{\nu]}\phi=0$ for a scalar~$\phi$), which saturates the
unitarity bound~\cite{Mack:1975je,Weinberg:2012cd}. By the factorization, we
mean that the theory factorizes into the free Maxwell sector and a sector~$X$,
i.e., that
\begin{align}
   &\langle F_{\mu_1\nu_1}(x_1)\cdots F_{\mu_n\nu_n}(x_n)
   O_1(y_1)\cdots O_m(y_m)\rangle
\notag\\
   &=\langle F_{\mu_1\nu_1}(x_1)\cdots F_{\mu_n\nu_n}(x_n)\rangle
   \langle O_1(y_1)\cdots O_m(y_m)\rangle
\label{eq:(4.4)}
\end{align}
for any local operators~$O_j$ of~$X$. This is stronger than $F_{\mu\nu}$ being a
free field, which fixes the correlation functions of~$F_{\mu\nu}$ alone to be
those of a free Maxwell field but does not by itself imply the factorization.
This is expected for a free field in a unitary conformal field theory, but,
since we are not aware of a general theorem that guarantees it, we state it as
an assumption. The local deformations are then classified as follows.
\begin{itemize}
\item[(i)] Deformations of the Maxwell sector alone. The only marginal one,
$F_{\mu\nu}F_{\mu\nu}$, merely changes the normalization of the free gauge field;
it changes the value of~$e_*$, with the other couplings held fixed. Along it,
$\gamma_A=0$ and~$de_\tau/d\tau=0$ hold exactly, and the fixed point belongs to
a line of fixed points parametrized by~$e_*$, which are physically equivalent
as far as local operators are concerned: the direction of the gauge coupling is
redundant.\footnote{%
This statement concerns local operators. If the gauge group is compact, i.e.,
$U(1)$ rather than~$\mathbb{R}$, the charges are quantized, and the rescaling
of the gauge field changes the expectation values of Wilson and 't~Hooft line
operators; the gauge coupling is then a genuine, exactly marginal parameter of
the free Maxwell theory rather than a redundant one. In either case, the
Maxwell sector remains free and decoupled from~$X$.} The other deformations,
such as~$(F_{\mu\nu}F_{\mu\nu})^2$, are irrelevant.
\item[(ii)] Deformations of~$X$ alone. They do not involve the gauge field and
preserve the factorization.
\item[(iii)] Deformations that couple the two sectors, i.e., gauge-invariant
local operators of the form~$F_{\mu\nu}O_{\mu\nu}$ or of higher dimension. By the
unitarity bounds, $\Delta_O\geq2$, with equality only for a free field
satisfying~$\partial_\mu O_{\mu\nu}=0$~\cite{Mack:1975je}; a descendant such
as~$\partial_{[\mu}V_{\nu]}$ has~$\Delta_O\geq4$. Hence $\Delta_{FO}\geq4$, and such
an operator is irrelevant or, for~$\Delta_O=2$, a kinetic
mixing~$F_{\mu\nu}F'_{\mu\nu}$ with another free Maxwell
field~$F'_{\mu\nu}=O_{\mu\nu}$ in~$X$~\cite{Hofman:2018lfz}, which can be removed
by a linear redefinition of the two gauge fields and at most changes the value
of~$e_*$, as in~(i).
\item[(iv)] Deformations of the gauge symmetry itself, such as the minimal
coupling to a conserved current of~$X$. In our formulation, the gauge
transformation~\eqref{eq:(2.23)} is fixed up to the value of~$e_\tau$, so that
the only such deformation is a change of~$e_\tau$, i.e., the deformation
by~$F_{\mu\nu}F_{\mu\nu}$ in~(i).
\end{itemize}

To see what this implies for the flow of~$e_\tau$, we divide the
couplings~$\lambda_i$ into those of the deformations~(i) and~(ii), which we
denote collectively by~$\lambda_{\mathrm{I}}$, and those of~(iii), denoted
by~$\lambda_{\mathrm{II}}$; by~(iv), no other type arises. If only the
deformations~(i) and~(ii) are switched on, the theory remains the product of a
(deformed) Maxwell sector and a (deformed) sector~$X$, i.e., the
factorization~\eqref{eq:(4.4)} persists, and the flow cannot generate the
couplings~$\lambda_{\mathrm{II}}$. The subspace~$\lambda_{\mathrm{II}}=0$ is thus
invariant under the flow, and, at linear order, the
couplings~$\lambda_{\mathrm{I}}$ do not feed~$\lambda_{\mathrm{II}}$: the stability
matrix is block triangular,
\begin{equation}
   \frac{d}{d\tau}
   \begin{pmatrix}\delta\lambda_{\mathrm{I}}\\
   \delta\lambda_{\mathrm{II}}\end{pmatrix}
   =\begin{pmatrix}M_{\mathrm{I}}&N\\0&M_{\mathrm{II}}\end{pmatrix}
   \begin{pmatrix}\delta\lambda_{\mathrm{I}}\\
   \delta\lambda_{\mathrm{II}}\end{pmatrix}.
\label{eq:(4.5)}
\end{equation}
Its eigenvalues are those of~$M_{\mathrm{I}}$ and~$M_{\mathrm{II}}$. All the
eigenvalues of~$M_{\mathrm{II}}$ correspond to irrelevant directions, since the
deformations~(iii) are irrelevant, apart from the kinetic mixing, which reduces
to~(i). The relevant and marginally relevant eigenvalues therefore belong
to~$M_{\mathrm{I}}$, and the corresponding eigenvectors have no component
along~$\lambda_{\mathrm{II}}$. Moreover, a deformation of~$X$ alone does not
affect the Maxwell sector, and vice versa, so that $M_{\mathrm{I}}$ is itself
block diagonal; in the Maxwell block, the only marginal deformation
is~$F_{\mu\nu}F_{\mu\nu}$, and the others are irrelevant. The relevant and
marginally relevant directions are thus spanned by~$F_{\mu\nu}F_{\mu\nu}$ and
the deformations of~$X$ alone. Along~$F_{\mu\nu}F_{\mu\nu}$, the gauge field
remains free, and, along the deformations of~$X$ alone, the Maxwell sector, and
hence~$D_T$, is unchanged; in either case, $\gamma_A=0$. By
Eq.~\eqref{eq:(4.3)}, none of these directions makes~$e_\tau$ run;
$(\partial\gamma_A/\partial\lambda_i)_*\neq0$ only for irrelevant deformations,
such as those of~(iii) and the higher-derivative deformations of the Maxwell
sector in~(i). The argument so far is at linear order. To see that $\gamma_A=0$
holds exactly, note that a renormalized trajectory emanating from the fixed
point is obtained by flowing from an infinitesimal relevant deformation, i.e.,
by the above, from a deformation of~$X$ alone. The theory then remains, along
the whole flow, the product of the free Maxwell sector and a deformed
sector~$X$, since the two sectors flow independently. Along such a trajectory,
$\gamma_A=0$ thus holds exactly, and the gauge field remains free.

QED with a Dirac fermion of mass~$m$ provides an example of a fixed point
with~$e_*\neq0$. For~$\Lambda\gg m$, $e_\tau$ decreases logarithmically toward
the IR as in massless QED (Sect.~\ref{sec:4.2}). For~$\Lambda\ll m$, the
fermion decouples: $\rho(\sigma^2)$ in~Eq.~\eqref{eq:(3.9)} starts
at~$\sigma^2=4m^2$, apart from multiphoton contributions suppressed by powers
of~$\sigma^2/m^2$, so that $sD_T(s)=Z+O(s/m^2)$, and~$e_\tau^2\to e_*^2=Z$, the
squared physical charge, with~$\gamma_A\simeq e_\tau^2\Lambda^2/(60\pi^2m^2)$ at
one loop. The IR fixed point is the free Maxwell theory, which is conformally
invariant, and the factorization holds trivially with~$X$ empty. It is
approached along irrelevant directions, such as the Uehling
term~$\partial_\lambda F_{\mu\nu}\partial_\lambda F_{\mu\nu}/m^2$, and nothing leads
out of it toward the UV, since the charged fermion is not a degree of freedom
of the free Maxwell theory. Toward the UV, the trajectory instead approaches
massless QED and hits the Landau pole; strictly, it is thus not a renormalized
trajectory, in accordance with the triviality of
QED~\cite{Gockeler:1997dn,Kim:2000rr,Kim:2001am}, and the above picture holds
with a finite~$\Lambda_0$ below the pole.

\subsection{Summary}
\label{sec:4.4}
In summary, in~$D=4$, the $\beta$~function of the gauge coupling,
$\beta=\gamma_Ae$, suitably normalized, is nonnegative on any unitary
renormalized trajectory, so that the gauge coupling~$e_\tau$ never increases
toward the IR, irrespective of the details of the system. At a fixed point
with~$e_*=0$, the gauge coupling is irrelevant or marginally irrelevant; such a
fixed point cannot be the UV fixed point of an interacting $U(1)$ gauge theory.
At a fixed point with~$e_*\neq0$, the gauge field is free. Such a fixed point
can be reached in the IR, as in QED with massive charged particles, which flows
to the free Maxwell theory with~$e_*^2=Z$, the residue of the massless pole
in~Eq.~\eqref{eq:(3.6)}, i.e., the squared physical charge measured at long
distances. If the fixed point is conformally invariant and the free Maxwell
sector factorizes, no relevant or marginally relevant local deformation makes
the gauge coupling run, and the fixed point cannot be the UV fixed point of an
interacting $U(1)$ gauge theory either. Within this scope, an interacting
$U(1)$ gauge theory cannot be obtained as an asymptotically safe theory by
supplementing the minimal coupling with other gauge-invariant interactions, as
long as unitarity is maintained and gravity is absent.

\section{Nonunitary fixed point: QED with the Pauli term in the large-$N_f$ limit}
\label{sec:5}
Corollary~\ref{thm:1} can also be used to test approximate calculations. If a
truncated or approximate calculation yields a fixed point
with~$\gamma_A^*<-\epsilon$, it is an artifact of the approximation if the
theory is unitary; if the approximation is reliable, the continuum theory at
the fixed point is not unitary. Care is also needed in what is regarded as the
gauge coupling. Our results concern the gauge coupling defined through the
gauge transformation~\eqref{eq:(2.23)}, whose $\beta$~function is given
by~Eq.~\eqref{eq:(2.26)}, or, equivalently, the effective
charge~\eqref{eq:(3.13)}. A coupling defined differently in an approximation,
e.g., as the coefficient of a particular term in a truncated Wilson action,
need not obey Eq.~\eqref{eq:(2.26)}, and its relevance does not necessarily
reflect that of the gauge coupling.

In this section, we present an example of such a nonunitary fixed point. We
consider QED with $N_f$ flavors of Dirac fermions supplemented by the Pauli
term~$\kappa\Bar{\psi}\sigma_{\mu\nu}F_{\mu\nu}\psi$ in the leading large-$N_f$
approximation (see, e.g.,
Refs.~\cite{Palanques-Mestre:1983ogz,Gracey:1996he,Holdom:2010qs}), in which
$\Tilde{e}^2:=e^2\tr(1)N_f$ and~$\Tilde{\kappa}:=\kappa\sqrt{\tr(1)N_f}$ are
held fixed, and the only nontrivial effect is the one-loop vacuum polarization.
The GFERG analysis of~Ref.~\cite{Nagao:2026ozv} shows that, in~$D=4$, the flow
equations
\begin{equation}
   \frac{d\Tilde{e}_\tau}{d\tau}=-\gamma_A\Tilde{e}_\tau,\qquad
   \frac{d\Tilde{\kappa}_\tau}{d\tau}=-(1+\gamma_A)\Tilde{\kappa}_\tau
\label{eq:(5.1)}
\end{equation}
have a fixed point at
\begin{equation}
   \Tilde{e}_*=0,\qquad\Tilde{\kappa}_*^2=-\frac{2}{C_2(0)}\simeq307,\qquad
   \gamma_A^*=-1,
\label{eq:(5.2)}
\end{equation}
where $C_2(0)<0$ is the coefficient of the $\Tilde{\kappa}^2$ contribution to
the vacuum polarization at zero momentum. At this fixed point, the gauge
coupling is relevant with the eigenvalue~$-\gamma_A^*=1$, which violates the
bound~\eqref{eq:(3.17)}. Strictly speaking, however, Eq.~\eqref{eq:(5.2)} is a
fixed point only in a reduced coupling space (see below), to which
Corollary~\ref{thm:1}, which concerns fixed points of the full flow, does not
directly apply. We therefore examine the transverse propagator directly and
test it against the spectral representation, which holds for any unitary
theory. The contribution of the Pauli term to the source~$\mathcal{J}_\nu$
in~Eq.~\eqref{eq:(3.7)} is $\kappa\partial_\mu(\Bar{\psi}\sigma_{\mu\nu}\psi)$,
whose two-point function has a positive spectral function, as in
Appendix~\ref{sec:B}. Neglecting the contribution of the minimal coupling,
i.e., of~$J_\nu$, which vanishes at the fixed point~\eqref{eq:(5.2)}
with~$\Tilde{e}_*=0$, and for massless fermions, we thus have
\begin{equation}
   D_T(s)^{-1}
   =s\left[Z_{\mathrm{IR}}
   -N_f\kappa^2s\left(C_T\ln\frac{\Lambda_0^2}{s}+\mathrm{const.}\right)
   \right],\qquad C_T>0,
\label{eq:(5.3)}
\end{equation}
where $\kappa$ denotes the dimensionful Pauli coupling, and $Z_{\mathrm{IR}}$ is
the coefficient~$1/e_0^2$ of the kinetic term in the bare action plus a
power-like contribution of order~$N_f\kappa^2\Lambda_0^2$ from the vacuum
polarization, whose sign depends on the regularization. For~$Z_{\mathrm{IR}}>0$,
$D_T(s)\simeq1/(Z_{\mathrm{IR}}s)$ in the IR, and the gauge field is free; for
$Z_{\mathrm{IR}}<0$, the photon has a negative massless residue, i.e., is a ghost.
The fixed point~\eqref{eq:(5.2)} corresponds to~$Z_{\mathrm{IR}}=0$, at which the
$F_{\mu\nu}^2$ term is tuned away, consistently with its location on the
separatrix between the two phases illustrated in~Fig.~2
of~Ref.~\cite{Nagao:2026ozv}. At~$Z_{\mathrm{IR}}=0$, the remaining kinetic term
is $F_{\mu\nu}\partial^2F_{\mu\nu}$, and
\begin{equation}
   D_T(s)\simeq-\frac{1}{N_f\kappa^2C_Ts^2\ln(\Lambda_0^2/s)}\qquad
   (s\to0).
\label{eq:(5.4)}
\end{equation}
This higher-derivative propagator gives $sD_T(s)\to-\infty$ as~$s\to0$,
whereas, for any~$D_T$ of the form~\eqref{eq:(3.6)},
\begin{equation}
   \lim_{s\to0^+}sD_T(s)=Z\geq0,
\label{eq:(5.5)}
\end{equation}
by the dominated convergence theorem
with~$\int_0^{M^2}d\sigma^2\,\rho(\sigma^2)<\infty$. The transverse photon
propagator at this fixed point thus cannot be represented with a positive
spectral function.

The logarithm in~Eq.~\eqref{eq:(5.4)} reflects the fact that, at~$\gamma_A=-1$,
the operator~$F_{\mu\nu}\partial^2F_{\mu\nu}$ becomes marginal and its coefficient
keeps flowing~\cite{Nagao:2026ozv}; Eq.~\eqref{eq:(5.2)} is thus a fixed point
only of the flow of~$\Tilde{e}_\tau$ and~$\Tilde{\kappa}_\tau$. This does not
affect the conclusion, since Eq.~\eqref{eq:(5.5)} holds for any unitary theory,
scale invariant or not. It also persists in the continuum
limit~$\Lambda_0\to\infty$: writing
$\ln(\Lambda_0^2/s)=\ln(\Lambda_0^2/\mu^2)+\ln(\mu^2/s)$ and absorbing the
factor~$\ln(\Lambda_0^2/\mu^2)$ into the normalization of the gauge field, we
find the renormalized transverse propagator
$-1/\{s^2[1+\ln(\mu^2/s)/\ln(\Lambda_0^2/\mu^2)]\}$, up to a positive factor,
which approaches~$-1/s^2$ as~$\Lambda_0\to\infty$ at fixed~$s$; in either case,
$sD_T(s)\to-\infty$ as~$s\to0$. Within the leading large-$N_f$ approximation,
this fixed point therefore cannot be regarded as a unitary UV completion of
QED. At finite~$N_f$, the fixed point disappears for~$N_f$ below
about~$56$~\cite{Nagao:2026ozv}, consistently with Corollary~\ref{thm:1}.

\section{Conclusion}
\label{sec:6}
In this paper, we have shown that, in 4D $U(1)$ gauge theory, the
$\beta$~function of the gauge coupling in the Wilsonian ERG, suitably
normalized, is nonnegative on any unitary renormalized trajectory, irrespective
of the field content and other interactions, including non-Abelian gauge and
Yukawa interactions; gravity is the only exception. In the GFERG, the gauge
coupling is defined through the gauge symmetry of the Wilson action, and its
$\beta$~function is given by the anomalous dimension of the gauge field
as~$\beta=\gamma_Ae$, Eq.~\eqref{eq:(2.26)}. With the normalization
condition~\eqref{eq:(3.12)}, the squared gauge coupling is exactly the
effective charge of the bare theory, and $\gamma_A+\epsilon$ is exactly given
by its logarithmic slope, Eq.~\eqref{eq:(3.14)}. If the theory is unitary, the
spectral representation with a positive spectral function then gives
$\gamma_A\geq-\epsilon$ at every scale along the renormalized trajectory
(Theorem~\ref{thm:flow}), and unitarity at a fixed point
gives~$\gamma_A^*\geq-\epsilon$ (Corollary~\ref{thm:1}), with equality only
when the gauge field is free. This is the ERG counterpart of the classic
observation that the effective charge increases monotonically toward short
distances. Consequently, in 4D, at a fixed point with a vanishing gauge
coupling, the gauge coupling is irrelevant or marginally irrelevant, whatever
other interactions are present, unless the gauge field has no source, and, at a
fixed point with a nonzero gauge coupling, the gauge field is free; under the
assumptions of conformal invariance and factorization of the free Maxwell
sector, no relevant or marginally relevant local deformation of such a fixed
point makes the gauge coupling run. The proof relies on three ingredients: the
gauge WT identity of the GFERG, Eq.~\eqref{eq:(2.22)}, and its consequence,
Eq.~\eqref{eq:(2.25)}; the exact relation between the two-point function of the
Wilson action and that of the flowed gauge field, Eq.~\eqref{eq:(2.29)}; and
the spectral representation with a positive spectral function. No truncation of
the Wilson action is involved. As an example, the fixed point of QED with the
Pauli term in the leading large-$N_f$ approximation, found in the reduced space
of the gauge and Pauli couplings, exhibits a transverse propagator incompatible
with the positivity condition~\eqref{eq:(5.5)}.

One may ask to what extent our conclusion depends on the particular choice of
the GFERG. The gradient flow equations~\eqref{eq:(2.3)} are not unique: within
the class of gauge-covariant parabolic flows that are linear in the Abelian
gauge potential, Eq.~\eqref{eq:(2.29)} holds with a modified smearing factor
in~Eq.~\eqref{eq:(2.30)}, which does not affect the argument
in~Sect.~\ref{sec:3}; more general nonlinear gauge-covariant flows would
require a separate analysis. One may also consider generalizations of the
Gaussian blocking kernels in~Eq.~\eqref{eq:(2.1)} for which the exact relation
for the two-point function is preserved up to a contact term, i.e., the
term~$-1$ on the left-hand side of~Eq.~\eqref{eq:(3.2)} is replaced by a
$\tau$-independent entire function of~$x$; the argument of Sect.~\ref{sec:3}
then remains unchanged. More fundamentally, our result rests on two facts: the
spectral positivity of the gauge-invariant two-point
function~$\langle F_{\mu\nu}F_{\rho\sigma}\rangle$, which makes the effective charge
nondecreasing in the momentum scale, and the relation between the running of
the gauge coupling and the normalization of the gauge field, which identifies
the $\beta$~function with the logarithmic slope of the effective charge. We
therefore expect that the same conclusion can be shown in the conventional ERG,
although there the gauge-noncovariant coarse graining makes the WT identity
more complicated. The advantage of the GFERG is that gauge invariance is
expressed in very simple terms and that the relation to the correlation
functions of the gauge field is as simple as Eq.~\eqref{eq:(2.29)}.

Our argument applies to a $U(1)$ factor of the gauge group in the presence of
non-Abelian gauge interactions, such as the hypercharge in the standard model,
but it does not extend to the non-Abelian gauge couplings themselves, in
accordance with the existence of asymptotically free theories. For a
non-Abelian gauge field, the field strength is not gauge invariant, and the
two-point function of the gauge potential is not required to have a positive
spectral function; indeed, the gluon propagator is expected to violate
positivity. The special role of non-Abelian gauge fields in realizing
asymptotic freedom~\cite{Coleman:1973sx} may be understood from this
perspective.

As emphasized above, our results do not apply to $U(1)$ gauge theory with
gravitational interactions. Theorem~\ref{thm:flow} and Corollary~\ref{thm:1}
concern a unitary quantum field theory in flat spacetime, in which $F_{\mu\nu}$
is a physical operator. In the presence of gravity, $F_{\mu\nu}$ is not
invariant under diffeomorphisms, and, as in non-Abelian gauge theory, its
two-point function computed in a fixed gauge for the metric fluctuations is not
required to have a positive spectral function. In asymptotically safe quantum
gravity, in particular, the $U(1)$ gauge coupling may become asymptotically
free or safe owing to the fluctuations of the
metric~\cite{Daum:2009dn,Harst:2011zx,Eichhorn:2017lry}, and, in a recent
computation of the photon spectral function~\cite{Kher:2025rve}, the spectral
function becomes negative in the UV regime dominated by graviton fluctuations.
Whether a counterpart of our argument exists in the presence of gravity is an
interesting open question.

Finally, our results may be of interest for gauge theories that emerge in
condensed-matter systems. In terms of the exponent~$\eta_A$ commonly used
there, defined by~$D_T(s)\propto s^{-1+\eta_A/2}$ at a fixed point, we have
$\eta_A=2(\epsilon+\gamma_A^*)$. Equation~\eqref{eq:(2.25)} then implies
$\eta_A=4-D$ at any fixed point with~$e_*\neq0$, in agreement with the known
result for the charged fixed point of the superconducting transition
in~$D=3$~\cite{Herbut:1996ut} (see also Sect.~4.4 of Ref.~\cite{Herbut:2007mcp}
for recent developments) and of the Abelian Higgs model near four
dimensions~\cite{Ihrig:2019kfv}, while Corollary~\ref{thm:1} gives the
bound~$\eta_A\geq0$ in any~$D\geq3$, with equality only for a free gauge field.
In~$D=4$, our results imply that, on any Lorentz-invariant unitary renormalized
trajectory, the $\beta$~function of the gauge coupling is nonnegative, and that
the gauge field is free at any Lorentz-invariant unitary fixed point
with~$e_*\neq0$; if, in addition, the fixed point is conformally invariant and
the free Maxwell sector factorizes, the gauge coupling is not marginally
relevant (in fact redundant). This applies to QED-like theories in solids, such
as three-dimensional Dirac electrons coupled to the electromagnetic
field~\cite{Isobe:2012vh} and the emergent QED in quantum spin
ice~\cite{Hermele:2004zz}. In solids, however, Lorentz invariance is explicitly
broken, and fixed points with anisotropic velocities may
exist~\cite{Isobe:2015val}. The extension of our argument to such fixed points,
which would use the spectral positivity in the frequency direction at fixed
spatial momentum together with an anisotropic gradient flow, is left for future
study.

\section*{Acknowledgments}
We would like to thank Hidenori Sonoda for the development of, and
collaborative research on, the GFERG, on which the present work is based.
The work of H.S. was supported by JSPS KAKENHI Grant Number JP23739313 and by
the MEXT program ``Supporting Pioneering Research through AI for 1,000
Discovery Challenges (SPReAD),'' Grant Number JPMXP1726257479.
It was also partially supported by the Quantum and Spacetime Research
Institute, Kyushu University.
We gratefully acknowledge substantial assistance from Claude Opus 5.5
(Anthropic) in exploring possible approaches, in searching the relevant
literature, and in preparing the manuscript. The authors take full
responsibility for the content of this paper.

\appendix

\section{GFERG flow equation}
\label{sec:A}
Here, we reproduce the GFERG flow equation, Eq.~(2.8)
of~Ref.~\cite{Nagao:2026vaf}. By taking the $\Lambda$~derivative
of~Eq.~\eqref{eq:(2.1)}, we have

\begin{align}
   &-\Lambda\frac{\partial}{\partial\Lambda}
   \mathrm{e}^{S_\Lambda[A,\Bar{c},c,\Bar{\psi},\psi]}
\notag\\
   &=\int d^Dx\,
   \biggl[
   \frac{\delta}{\delta A_\mu(x)}
   \left(
   \left\{
   -\frac{2}{\Lambda^2}
   \left[
   \partial^2\delta_{\mu\nu}+(\alpha_0-1)\partial_\mu\partial_\nu
   \right]
   -(\epsilon+\gamma_A)\delta_{\mu\nu}
   \right\}\Hat{A}_\nu(x)
   +\frac{1}{\Lambda^2}\frac{\delta}{\delta A_\mu(x)}
   \right)
\notag\\
   &\qquad{}
   +\frac{\delta}{\delta c(x)}
   \left[
   \left(\frac{2}{\Lambda^2}
   \alpha_0\partial^2+\epsilon+\gamma_A\right)\Hat{c}(x)
   -\frac{2}{\Lambda^2}
   \frac{\delta}{\delta\Bar{c}(x)}\right]
\notag\\
   &\qquad{}
   +\frac{\delta}{\delta\Bar{c}(x)}
   \left[\gamma_{\Bar{c}}(\Lambda)+\epsilon+\gamma_A\right]
   \Hat{\Bar{c}}(x)
\notag\\
   &\qquad{}
   +\frac{\delta}{\delta\Bar{\psi}(x)}
   \biggl(
   \frac{2}{\Lambda^2}
   \Bigl\{
   \partial^2
   +2i\Lambda^\epsilon Z_A(\Lambda)^{-1}\Hat{A}_\mu(x)\partial_\mu
   -(\alpha_0-1)i\Lambda^\epsilon Z_A(\Lambda)^{-1}[\partial_\mu\Hat{A}_\mu(x)]
\notag\\
   &\qquad\qquad\qquad\qquad\qquad{}
   -\Lambda^{2\epsilon}Z_A(\Lambda)^{-2}\Hat{A}_\mu(x)\Hat{A}_\mu(x)
   \Bigr\}
   +\gamma_\psi
   \biggr)
   \Hat{\Bar{\psi}}(x)
\notag\\
   &\qquad{}
   +\frac{\delta}{\delta\psi(x)}
   \biggl(
   \frac{2}{\Lambda^2}
   \Bigl\{
   \partial^2
   -2i\Lambda^\epsilon Z_A(\Lambda)^{-1}\Hat{A}_\mu(x)\partial_\mu
   +(\alpha_0-1)i\Lambda^\epsilon Z_A(\Lambda)^{-1}[\partial_\mu\Hat{A}_\mu(x)]
\notag\\
   &\qquad\qquad\qquad\qquad\qquad{}
   -\Lambda^{2\epsilon}Z_A(\Lambda)^{-2}\Hat{A}_\mu(x)\Hat{A}_\mu(x)
   \Bigr\}
   +\gamma_\psi
   \biggr)
   \Hat{\psi}(x)
\notag\\
   &\qquad{}
   -\frac{i}{\Lambda}\frac{\delta}{\delta\psi(x)}
   \frac{\delta}{\delta\Bar{\psi}(x)}
   \biggr]
   \mathrm{e}^{S_\Lambda[A,\Bar{c},c,\Bar{\psi},\psi]},
\label{eq:(A.1)}
\end{align}
where we have used Eqs.~\eqref{eq:(2.3)}--\eqref{eq:(2.7)} and introduced
\begin{align}
   \Hat{A}_\mu(x)
   &:=A_\mu(x)+\frac{1}{\Lambda^2}\frac{\delta}{\delta A_\mu(x)},&&
\notag\\
   \Hat{c}(x)
   &:=c(x)+\frac{1}{\Lambda^2}\frac{\delta}{\delta\Bar{c}(x)},&
   \Hat{\Bar{c}}(x)
   &:=\Bar{c}(x)-\frac{1}{\Lambda^2}\frac{\delta}{\delta c(x)},
\notag\\
   \Hat{\psi}(x)
   &:=\psi(x)+\frac{i}{\Lambda}\frac{\delta}{\delta\Bar{\psi}(x)},&
   \Hat{\Bar{\psi}}(x)
   &:=\Bar{\psi}(x)-\frac{i}{\Lambda}\frac{\delta}{\delta\psi(x)}.
\label{eq:(A.2)}
\end{align}
Anomalous dimensions in~Eq.~\eqref{eq:(A.1)} are defined by
\begin{align}
   \gamma_A&:=-\Lambda\frac{d}{d\Lambda}\ln Z_A(\Lambda),&
   \gamma_{\Bar{c}}
   &:=-\Lambda\frac{d}{d\Lambda}\ln Z_{\Bar{c}}(\Lambda),
\notag\\
   \gamma_{\psi}
   &:=-\Lambda\frac{d}{d\Lambda}\ln Z_{\psi}(\Lambda).&&
\label{eq:(A.3)}
\end{align}
These anomalous dimensions are determined by normalization conditions on the
fields. In this paper, $\gamma_A$ is fixed by the normalization
condition~\eqref{eq:(3.12)} on the two-point function of the gauge field.
Another common choice is to require that the kinetic
term~$-(1/4)F_{\mu\nu}(x)F_{\mu\nu}(x)$ in~$S_\Lambda$ remain canonically
normalized as~$\Lambda$ is varied (this choice is adopted
in~Refs.~\cite{Nagao:2026vaf,Nagao:2026gbq,Nagao:2026uxd,Nagao:2026ozv}); see
the remark below~Eq.~\eqref{eq:(3.14)}.

\section{Spectral representation}
\label{sec:B}
Here, we derive the spectral representation of the two-point function of a
conserved current, Eq.~\eqref{eq:(4.1)}, and that of the field strength,
Eq.~\eqref{eq:(3.5)}. We work in four-dimensional Minkowski space with the
metric~$\eta_{\mu\nu}=\operatorname{diag}(-1,1,1,1)$, so that physical momenta
satisfy~$p^2=-\sigma^2\leq0$ and~$p^0\geq0$. The derivation applies to
general~$D\geq3$ with obvious changes; in Appendix~\ref{sec:B.2}, where the
dimension matters, we keep~$D$ general, and the restriction~$D\geq3$ is
explained there. We start with Eq.~\eqref{eq:(4.1)}, which is simpler.

\subsection{Conserved current}
\label{sec:B.1}
We assume that the Schwinger functions of the total source~$\mathcal{J}_\mu$
in~Eq.~\eqref{eq:(3.7)}, which is conserved and is the Euclidean counterpart
of a Hermitian current in Minkowski space, satisfy the OS axioms, in particular
reflection positivity. By the reconstruction theorem, we then have a Hilbert
space with a positive-definite inner product, a unitary representation of the
Poincar\'e group, and a unique invariant vacuum~$\lvert0\rangle$, and the
spectrum of the energy-momentum lies in the closed forward light cone.
Inserting a complete set of states~$\sum_n\lvert n\rangle\langle n\rvert=1$
into the Wightman function, we have
\begin{equation}
   \left\langle0\middle|\mathcal{J}_\mu(x)\mathcal{J}_\nu(y)
   \middle|0\right\rangle
   =\int\frac{d^4p}{(2\pi)^3}\,\mathrm{e}^{ip(x-y)}\rho_{\mu\nu}(p),
\label{eq:(B.1)}
\end{equation}
where
\begin{equation}
   \rho_{\mu\nu}(p)
   :=(2\pi)^3\sum_n\delta^4(p-p_n)
   \left\langle0\middle|\mathcal{J}_\mu(0)\middle|n\right\rangle
   \left\langle n\middle|\mathcal{J}_\nu(0)\middle|0\right\rangle
\label{eq:(B.2)}
\end{equation}
is a tempered distribution supported in the closed forward light cone (see,
e.g., Chap.~3 of Ref.~\cite{Streater:1989vi} and Ref.~\cite{Wightman:1956zz}),
which is positive in the sense that $f^{\mu*}\rho_{\mu\nu}(p)f^\nu\geq0$ for any
complex vector~$f^\mu$. Current conservation, $\partial^\mu\mathcal{J}_\mu(x)=0$,
implies $p^\mu\rho_{\mu\nu}(p)=0$, and Lorentz covariance then implies
\begin{equation}
   \rho_{\mu\nu}(p)=cp_\mu p_\nu\theta(p^0)\delta(p^2)
   +(p_\mu p_\nu-p^2\eta_{\mu\nu})\theta(p^0)\rho(-p^2),
\label{eq:(B.3)}
\end{equation}
where the factor~$\theta(p^0)$ reflects the spectral condition. To see the
positivity of~$c$ and~$\rho$, we take $f^\mu$ with only the component~$f^3$
nonzero. In the rest frame~$p^\mu=(\sigma,0,0,0)$ of a massive state,
$f^{\mu*}\rho_{\mu\nu}(p)f^\nu\propto|f^3|^2\sigma^2\rho(\sigma^2)$, and, for a
massless state~$p^\mu=(\omega,0,0,\omega)$, it is proportional
to~$c\omega^2|f^3|^2$. Hence $c\geq0$ and~$\rho(\sigma^2)\geq0$. For the part
of~$\mathcal{J}_\mu$ with scaling dimension three at the scale-invariant fixed
point considered in~Sect.~\ref{sec:4.2} (see the remark
above~Eq.~\eqref{eq:(4.1)}), $\rho_{\mu\nu}(p)$ has mass dimension two. Scale
invariance then requires that $c=0$, since $c$ would have to be dimensionful,
and that $\rho(-p^2)$ be a constant, $C_J:=\rho(-p^2)\geq0$. Substituting
$\rho_{\mu\nu}(p)=C_J(p_\mu p_\nu-p^2\eta_{\mu\nu})\theta(p^0)$
into~Eq.~\eqref{eq:(B.1)} and writing it as an integral over the mass~$\sigma$,
with~$\rho(\sigma^2)=C_J$, we have
\begin{align}
   &\left\langle0\middle|\mathcal{J}_\mu(x)\mathcal{J}_\nu(y)
   \middle|0\right\rangle
\notag\\
   &=\int_0^\infty d\sigma^2\,\rho(\sigma^2)
   (-\partial_\mu\partial_\nu+\partial^2\eta_{\mu\nu})
   \int\frac{d^4p}{(2\pi)^3}\,\mathrm{e}^{ip(x-y)}\theta(p^0)\delta(p^2+\sigma^2)
\notag\\
   &=\int_0^\infty d\sigma^2\,\rho(\sigma^2)
   (-\partial_\mu\partial_\nu+\partial^2\eta_{\mu\nu})
   \int\frac{d^3p}{(2\pi)^32p^0}\,
   \mathrm{e}^{ip(x-y)},\qquad p^0:=\sqrt{p_ip_i+\sigma^2}.
\label{eq:(B.4)}
\end{align}
This gives the time-ordered function, up to contact terms,
\begin{align}
   &\left\langle0\middle|T\mathcal{J}_\mu(x)\mathcal{J}_\nu(y)
   \middle|0\right\rangle
\notag\\
   &=\int_0^\infty d\sigma^2\,\rho(\sigma^2)
   (-\partial_\mu\partial_\nu+\partial^2\eta_{\mu\nu})
   \int\frac{d^3p}{(2\pi)^32p^0}\,
   \left[\mathrm{e}^{ip(x-y)}\theta(x^0-y^0)+\mathrm{e}^{ip(y-x)}
   \theta(y^0-x^0)\right]
\notag\\
   &=\int_0^\infty d\sigma^2\,\rho(\sigma^2)
   (-\partial_\mu\partial_\nu+\partial^2\eta_{\mu\nu})
   \int\frac{d^4p}{(2\pi)^4i}\,\mathrm{e}^{ip(x-y)}
   \frac{1}{p^2+\sigma^2-i\varepsilon}.
\label{eq:(B.5)}
\end{align}
The analytic continuation $\mathcal{J}_0(x)\to-i\mathcal{J}_0(x)$,
$x^0\to ix_0$, and~$p^0\to ip_0$ then gives the spectral representation of the
Schwinger function,
\begin{equation}
   \left\langle\mathcal{J}_\mu(x)\mathcal{J}_\nu(y)\right\rangle
   =\int_0^\infty d\sigma^2\,\rho(\sigma^2)
   (-\partial_\mu\partial_\nu+\partial^2\delta_{\mu\nu})
   \int\frac{d^4p}{(2\pi)^4}\,\mathrm{e}^{ip(x-y)}\frac{1}{p^2+\sigma^2},
\label{eq:(B.6)}
\end{equation}
or, in momentum space,
\begin{align}
   \left\langle\mathcal{J}_\mu(k)\mathcal{J}_\nu(p)\right\rangle
   &=(k_\mu k_\nu-k^2\delta_{\mu\nu})
   C_J\int_0^\infty d\sigma^2\,
   \frac{1}{k^2+\sigma^2}\delta(k+p)
\notag\\
   &=(k^2\delta_{\mu\nu}-k_\mu k_\nu)
   \left[C_J\ln k^2+\mathrm{const.}\right]\delta(k+p).
\label{eq:(B.7)}
\end{align}
Here, the $\sigma^2$ integral, which diverges logarithmically, has been
subtracted; the subtraction changes the result only by a polynomial in~$k$,
i.e., by contact terms, and the constant depends on it. This reproduces
Eq.~\eqref{eq:(4.1)}.

If $C_J=0$, the Wightman function of~$\mathcal{J}_\mu$ vanishes, and so does the
norm of the state~$\mathcal{J}_\mu(f)\lvert0\rangle$ for any test function~$f$;
the Reeh--Schlieder theorem~\cite{Reeh:1961ujh,Streater:1989vi} then
implies~$\mathcal{J}_\mu=0$. Hence $C_J>0$ unless~$\mathcal{J}_\mu=0$. As a
check of the sign, note that, in the Euclidean action, the current couples to
the gauge field as~$e\int d^4x\,A_\mu\mathcal{J}_\mu$, without a factor of~$i$:
for the spatial components, the Minkowski interaction~$-eA_i\mathcal{J}_i$,
with real~$A_i$ and Hermitian~$\mathcal{J}_i$, gives
$iS_M\supset-ie\int dx^0\,d^3x\,A_i\mathcal{J}_i\to
e\int dx_0\,d^3x\,A_i\mathcal{J}_i$ under~$x^0\to ix_0$, as
in~Eq.~\eqref{eq:(B.6)}. Integrating out the other fields then gives the
transverse propagator $D_T(s)^{-1}=s[1-e^2(C_J\ln s+\mathrm{const.})]+O(e^4)$ of
the canonically normalized gauge field, which exhibits screening. For a single
free Dirac fermion, $C_J=1/12\pi^2$, and the resulting
flow~$de_\tau/d\tau=-e_\tau^3/12\pi^2+O(e_\tau^5)$ reproduces the familiar
one-loop $\beta$~function of~QED.

\subsection{Field strength}
\label{sec:B.2}
For the field strength, Condition~\ref{cond:1} and the reconstruction theorem
provide the same structure, and inserting a complete set of states into the
Wightman function, we have
\begin{equation}
   \left\langle0\middle|F_{\mu\nu}(x)F_{\rho\sigma}(y)\middle|0\right\rangle
   =\int\frac{d^4p}{(2\pi)^4}\,\mathrm{e}^{ip(x-y)}\rho_{\mu\nu,\rho\sigma}(p),
\label{eq:(B.8)}
\end{equation}
where $\rho_{\mu\nu,\rho\sigma}(p)$ is a tempered distribution supported in the
closed forward light cone, which is positive in the sense that
$c_{\mu\nu}^*\rho_{\mu\nu,\rho\sigma}(p)c_{\rho\sigma}\geq0$ for any complex
coefficients~$c_{\rho\sigma}$. The contribution of the vacuum vanishes because
$\langle0\rvert F_{\mu\nu}\lvert0\rangle=0$ by Lorentz invariance. The Bianchi
identity gives $p_{[\lambda}\rho_{\mu\nu],\rho\sigma}(p)=0$, and similarly for the
second pair of indices; hence $\rho_{\mu\nu,\rho\sigma}(p)$ is of the
form~$p_\mu X_{\nu,\rho\sigma}-p_\nu X_{\mu,\rho\sigma}$, and similarly in the second
pair, so that
$\rho_{\mu\nu,\rho\sigma}(p)=p_\mu p_\rho Y_{\nu\sigma}-p_\mu p_\sigma Y_{\nu\rho}
-p_\nu p_\rho Y_{\mu\sigma}+p_\nu p_\sigma Y_{\mu\rho}$. Lorentz covariance gives
$Y_{\nu\sigma}=\eta_{\nu\sigma}\varrho(p)+p_\nu p_\sigma\varrho'(p)$, and the second
term drops out. This leaves a single tensor structure,
\begin{align}
   \rho_{\mu\nu,\rho\sigma}(p)
   &=T_{\mu\nu,\rho\sigma}(p)\varrho(p),
\notag\\
   \varrho(p)&=2\pi\theta(p^0)
   \left[Z\delta(p^2)+\int_0^\infty d\sigma^2\,\rho(\sigma^2)\delta(p^2+\sigma^2)
   \right],
\label{eq:(B.9)}
\end{align}
where $T_{\mu\nu,\rho\sigma}(p)$ is given by~Eq.~\eqref{eq:(3.4)} with
$\delta_{\mu\nu}$ replaced by~$\eta_{\mu\nu}$. In~$D=3$, if parity is broken,
$\rho_{\mu\nu,\rho\sigma}(p)$ may in addition contain a parity-odd structure
involving the $\epsilon$~tensor; it does not contribute to the coefficient
of~$T_{\mu\nu,\rho\sigma}$, which defines~$D_T$ in~Eq.~\eqref{eq:(3.3)}, and the
positivity of~$\rho_{\mu\nu,\rho\sigma}(p)$ still implies the positivity of this
coefficient.

To see the positivity of~$Z$ and~$\rho$, we take $c_{\rho\sigma}$ with only the
components~$c_{01}$ and~$c_{10}=-c_{01}$ nonzero. In the rest
frame~$p^\mu=(\sigma,0,0,0)$ of a massive state, $T_{01,01}(p)=\sigma^2>0$, and
for a massless state~$p^\mu=(\omega,0,0,\omega)$, $T_{01,01}(p)=\omega^2>0$.
Hence $Z\geq0$ and~$\rho(\sigma^2)\geq0$. Two further properties of~$\rho$
should be distinguished. First, in the IR,
$\int_0^{M^2}d\sigma^2\,\rho(\sigma^2)<\infty$, as used in~Eq.~\eqref{eq:(5.5)}.
Being a positive tempered distribution, $\rho_{\mu\nu,\rho\sigma}(p)$ is a positive
measure, which is finite on any compact region of momentum space; we take the
part~$K$ of the closed forward light cone with~$M\leq p^0\leq2M$. Summing
$c_{\mu\nu}^*\rho_{\mu\nu,\rho\sigma}(p)c_{\rho\sigma}$ over the choices of~$c_{\mu\nu}$
with only $c_{0i}=-c_{i0}$ nonzero ($i=1$, \dots, $D-1$), we obtain the positive
measure~$\sum_iT_{0i,0i}(p)\varrho(p)$, where
\begin{equation}
   \sum_iT_{0i,0i}(p)=(D-1)(p^0)^2-p_ip_i=(D-2)(p^0)^2+\sigma^2\geq(D-2)M^2
   \qquad\text{in~$K$}.
\label{eq:(B.10)}
\end{equation}
Using $\theta(p^0)\delta(p^2+\sigma^2)\,d^Dp=d^{D-1}p/(2p^0)$, we thus have, up
to a positive normalization constant,
\begin{equation}
   (D-2)M^2\int_0^{M^2}d\sigma^2\,\rho(\sigma^2)V(\sigma^2)
   \leq\int_Kd^Dp\,\sum_iT_{0i,0i}(p)\varrho(p)<\infty,
\label{eq:(B.11)}
\end{equation}
where $V(\sigma^2)$, the invariant volume of the part of the
hyperboloid~$p^2=-\sigma^2$ in~$K$, is bounded from below by a positive
constant for~$0\leq\sigma^2\leq M^2$. Hence
$\int_0^{M^2}d\sigma^2\,\rho(\sigma^2)<\infty$ for~$D\geq3$. In~$D=2$, the tensor
factor reduces to~$\sigma^2$, which vanishes as~$\sigma^2\to0$, and the
argument fails; indeed, in two dimensions, $F_{\mu\nu}$ is dual to a
pseudoscalar, and the free Maxwell field has no propagating degrees of freedom
(see the remark below~Eq.~\eqref{eq:(3.6)}). Second, in the UV, since
$\rho_{\mu\nu,\rho\sigma}$ is tempered, $\rho$ is polynomially bounded.

The Schwinger function at separated points is the analytic continuation of the
Wightman function. As for~$\mathcal{J}_\mu$ from~Eq.~\eqref{eq:(B.4)}
to~Eq.~\eqref{eq:(B.6)}, the Fourier transform of the Schwinger function is
obtained from~Eqs.~\eqref{eq:(B.8)} and~\eqref{eq:(B.9)} by replacing
$\eta_{\mu\nu}\to\delta_{\mu\nu}$ in~$T_{\mu\nu,\rho\sigma}$ and
$2\pi\theta(p^0)\delta(p^2+\sigma^2)\to1/(k^2+\sigma^2)$, up to a polynomial
in~$k$, which corresponds to contact terms; with our normalization
of~Eq.~\eqref{eq:(B.8)}, a free scalar field of mass~$\sigma$ has the spectral
function~$2\pi\theta(p^0)\delta(p^2+\sigma^2)$. When $\rho(\sigma^2)$ grows at
large~$\sigma^2$, the integral over~$\sigma^2$ does not converge, and we
subtract from~$1/(k^2+\sigma^2)$, for~$\sigma^2\geq M^2$, its Taylor polynomial
in~$k^2$ of a sufficiently high degree,
$Q_{\sigma^2}(k^2)=\sum_{n=0}^{N-1}(-k^2)^n/(\sigma^2)^{n+1}$. The subtracted
integral converges, and changing the subtraction prescription, e.g., the
degree~$N$ or the point~$\sigma^2=M^2$ from which the subtraction starts,
changes the result only by a polynomial in~$k^2$, i.e., by contact terms, which
are not determined by the Wightman function at separated points in any case.
This gives Eq.~\eqref{eq:(3.5)}.

\end{document}